\documentclass[letterpaper]{article} %
\usepackage{aaai2027}  %
\usepackage[hyphens]{url}  %
\usepackage{graphicx} %
\usepackage{natbib}  %
\usepackage{caption} %
\usepackage{algorithm}
\usepackage{algorithmic}

\usepackage{multirow}
\usepackage{amsmath}
\usepackage{amsthm}
\usepackage{cleveref}

\usepackage{microtype} %

\newtheorem{example}{Example}
\newtheorem{theorem}{Theorem}

\newtheorem{definition}{Definition}

\newtheorem{proposition}{Proposition}

\newtheorem{remark}{Remark}

\usepackage{booktabs}

\usepackage{xcolor}
\usepackage{tikz}
\usetikzlibrary{arrows.meta,positioning}

\title{Minimal Rational Synthesis}
\author{
    Written by AAAI Press Staff\textsuperscript{\rm 1}\thanks{With help from the AAAI Publications Committee.}\\
    AAAI Style Contributions by Peter Patel Schneider,
    Sunil Issar,\\
    J. Scott Penberthy,
    George Ferguson,
    Hans Guesgen,
    Francisco Cruz\equalcontrib\corresponding,
    Marc Pujol-Gonzalez\equalcontrib\corresponding
}
\affiliations{
    \textsuperscript{\rm 1}Association for the Advancement of Artificial Intelligence\\

    1101 Pennsylvania Ave, NW Suite 300\\
    Washington, DC 20004 USA\\
    proceedings-questions@aaai.org
}

\title{Minimal Rational Synthesis (Extended Version)}
\author {
    Kokulan Thangasuthan\textsuperscript{\rm 1,\rm 2},
    Muhammad Najib\textsuperscript{\rm 2},
    Ignacio Carlucho\textsuperscript{\rm 2}
}
\affiliations {
    \textsuperscript{\rm 1}University of Edinburgh, UK\\
    \textsuperscript{\rm 2}Heriot-Watt University, UK\\
    K.Thangasuthan@sms.ed.ac.uk, m.najib@hw.ac.uk, ignacio.carlucho@hw.ac.uk
}

\begin{document}

\maketitle

\begin{abstract}
Cooperative rational synthesis asks whether a multi-agent system has a Nash-equilibrium outcome satisfying a system objective. Existing procedures decide this question and may return an ultimately periodic witness, but nothing makes this witness short, and it may contain unnecessary steps in its prefix or loop.
We introduce Minimal Rational Synthesis (MRS): given a winner set, the set of players whose goals are satisfied, compute a shortest lasso witness for an equilibrium outcome with exactly these winners.
The difficulty is that a shortest accepting lasso need not be the outcome of an equilibrium, since losing players must remain punishable after any deviation. We solve this by restricting the product of the game and the automata for the objectives to punishing-secure states and transitions, and computing a shortest accepting lasso in the restricted graph. We prove that the construction is correct and minimal. Minimising the witness has the same complexity as deciding existence in the LTL--LTL and GR(1)--LTL settings, while the decision problem MRS-D is NP-complete in the GR(1)--GR(1) setting. We implement MRS in EVE. On 70 benchmarks, it never returns a longer witness than EVE for the same winner set, returns a shorter one on 46, and keeps the scalability of EVE's GR(1) construction.
\end{abstract}

\begin{links}
    \link{Code}{https://github.com/KayThangan/mrs}
\end{links}

\section{Introduction}

Multi-agent reactive systems are naturally modelled as games among players with temporal goals. Rational synthesis and rational verification are the equilibrium analogues of reactive synthesis and model checking: rational synthesis constructs an equilibrium profile whose outcome satisfies a specification, and rational verification checks whether a property holds on some or all equilibrium outcomes \cite{fisman2010rational,wooldridge2016rv,gutierrez2020automated}. We work with Boolean temporal objectives: each player either satisfies its objective or does not. \emph{Cooperative Rational Synthesis} (CRS) asks whether some Nash equilibrium has an outcome that satisfies the system objective \cite{fisman2010rational,kupferman2016synthesis}. In rational verification, this is the \textsc{E-Nash} problem for that objective \cite{wooldridge2016rv,gutierrez2020automated}. Our finite-game setting covers Concurrent Game Structures (CGSs) and Reactive Modules Games (RMGs), the input formalisms supported by EVE \cite{gutierrez2018eve}.

Existing automata- and game-based procedures, such as the one in EVE, are \emph{decision} procedures: they establish that an equilibrium outcome exists, and may extract a witness from the \emph{accepting product}, the synchronised product of the game with automata that check the objectives. Because the game and the automata are finite, it suffices to consider \emph{ultimately periodic} witnesses, or \emph{lassos} $\pi=uv^\omega$: a finite prefix $u$ followed by a cycle $v$ that repeats forever. The standard construction, however, does not minimise the length $|u|+|v|$ of the lasso it returns \cite{gutierrez2020automated}. Which lasso is returned depends on the search order, the choice of accepting SCC or strategy, the automata translation, and the extraction heuristics, so it certifies that an equilibrium exists but need not be the shortest such certificate. This raises a concrete optimisation problem: what is the shortest equilibrium witness? Since the lasso is the finite representation of the equilibrium outcome that the procedure exposes, a shorter one is easier to inspect and compare.

However, the problem is not simply that of finding a shortest accepting lasso. Fix a set $W$ of \emph{winners}, the players whose goals are satisfied on the outcome, and call the others \emph{losers}. In a Nash equilibrium, no loser can benefit from a unilateral deviation, which is typically ensured by \emph{punishment}: if a loser deviates, the other players switch to a strategy that keeps their goal unsatisfied. A shortest accepting lasso, however, need not keep every loser \emph{punishable} in this way: a loser may follow it up to some position and then deviate profitably, in which case no equilibrium supports it.

Our aim in this work is to address this problem without changing the Nash condition. To this end, we introduce \emph{Minimal Rational Synthesis} (MRS). Given $W$, MRS builds the product $H_W$, whose accepting lassos satisfy the specification and have exactly the winners in $W$, restricts it to the \emph{punishing-secure} subgraph $\widehat{H}_W$, in which every loser remains punishable, and returns a shortest accepting lasso of $\widehat{H}_W$. Note that this lasso is shortest with respect to the constructed product, since language-equivalent automata may induce different products, and that ``minimal'' refers to its length rather than to a new equilibrium concept. All our results concern a fixed $W$, so that we only compare witnesses with the same payoff vector; for an unrestricted \textsc{E-Nash}/CRS instance, EVE first selects $W$ using its existing policy.

Shortest accepting lassos can be harder to compute than arbitrary ones when the acceptance condition has several components \cite{ehlers2010short,ehlers2019hard}; MRS avoids this by compiling punishment into a restriction of the graph, rather than into the acceptance condition. We consider three settings, LTL--LTL, GR(1)--LTL and GR(1)--GR(1), where the first component is the language of the players' goals and the second that of the specification; GR(1) is an important fragment of LTL for which rational verification has better complexity \cite{piterman2006reactive,gutierrez2023complexity}.

Our main complexity results, summarised in Table~\ref{tab:complexity}, show that minimisation has the same complexity as deciding existence in LTL--LTL and GR(1)--LTL (LTL--LTL \textsc{MRS-Out} is $2\textsc{EXPTIME}$-complete), whereas in GR(1)--GR(1) \textsc{MRS-D} is \textsc{NP}-complete, even when all players win, and the value problem \textsc{MRS-Val} is $\mathrm{FP}^{\mathrm{NP}[\log]}$-complete under metric reductions. We also implement exact procedures for each setting in EVE, and evaluate them on 70 experiments. The algorithm is simple by design, as it reuses well-established punishment and shortest-lasso techniques; this is precisely what allows us to prove correctness and minimality, and to characterise the cost of exact optimisation, a question that EVE does not address.

\begin{table}[t]
\centering
\small
\begin{tabular}{llll}
\toprule
Goals & Spec. & \textsc{MRS-D} & \textsc{MRS-Out} \\
\midrule
LTL & LTL & in $2\textsc{EXPTIME}$ & $2\textsc{EXPTIME}$-c \\
GR(1) & LTL & $\textsc{PSPACE}$-c & poly-space, exp-time \\
GR(1) & GR(1) & $\textsc{NP}$-c & in $\mathrm{FP}^{\mathrm{NP}}$, $\mathrm{FP}^{\mathrm{NP}[\log]}$-hard \\
\bottomrule
\end{tabular}
\caption{Complexity of MRS for a fixed winner set $W$, measured in the size of the explicit arena. Each row gives the logic of the players' goals and of the specification (LTL, or its GR(1) fragment). \textsc{MRS-D}: is there a witness of length at most a given bound $k$? \textsc{MRS-Out}: compute a shortest witness. $\mathrm{FP}^{\mathrm{NP}}$ ($\mathrm{FP}^{\mathrm{NP}[\log]}$): functions computable in polynomial time with polynomially (logarithmically) many calls to an \textsc{NP} oracle; ``-c'' abbreviates ``-complete''.}
\label{tab:complexity}
\end{table}

\paragraph{Related work.}
Rational synthesis studies the construction of equilibrium outcomes satisfying a temporal objective \cite{fisman2010rational,kupferman2022ltl}, while rational verification checks properties of equilibrium outcomes \cite{wooldridge2016rv,gutierrez2020automated}. EVE provides automated support for concurrent games \cite{gutierrez2018eve}. Existing work covers graph, concurrent, subgame-perfect, and stochastic settings \cite{condurache2018concurrent,brice2023rational,bruyere2024noncooperative,kwiatkowska2020multiplayer}, but does not optimise the length of a returned equilibrium witness. Short accepting lassos have been studied for automata emptiness and model-checking counterexamples \cite{ehlers2010short,ehlers2019hard}, without the strategic requirement that losing players remain punishable. Our punishing-secure restriction lifts the punishment-based characterisation of equilibria used by EVE \cite{gutierrez2020automated} from arena states to the product with the losers' automata, and the shortest-lasso searches applied on top of it are standard \cite{ehlers2010short}. MRS connects these two lines of work by minimising an accepting lasso after compiling punishment into a restriction of the graph.

\section{Preliminaries}

\paragraph{Arenas.}
We work with finite explicit-state games. Concurrent Game Structures (CGSs) and Reactive Modules Games (RMGs), the input formalisms supported by EVE, both induce finite arenas of the same form \cite{alur1999reactiveModules,alur2002atl,gutierrez2018eve}. Fix a finite set $AP$ of atomic propositions. An arena is
\[
A=\langle N,S,s_{\mathit{init}},(\mathit{Act}_i)_{i\in N},(\mathit{Av}_i)_{i\in N},\delta,\lambda\rangle,
\]
with finite player set $N$, finite state set $S$, initial state $s_{\mathit{init}}\in S$, and finite action sets $\mathit{Act}_i$. Each player has a non-empty set of available actions $\mathit{Av}_i:S\rightarrow 2^{\mathit{Act}_i}\setminus\{\emptyset\}$; we write $\vec{\mathit{Act}}=\prod_{i\in N}\mathit{Act}_i$ for the set of \emph{action profiles} and $\mathit{Av}(s)=\prod_{i\in N}\mathit{Av}_i(s)$ for the set of action profiles available at $s$. The transition function is deterministic on action profiles, $\delta(s,\vec a)\in S$ for $\vec a\in\mathit{Av}(s)$, and $\lambda:S\rightarrow 2^{AP}$ labels states. A game adds a temporal goal $\gamma_i$ per player, $G=(A,(\gamma_i)_{i\in N})$; the specification is a separate formula $\varphi$.

\paragraph{Plays and strategies.}
A play $\pi=s_0\vec a^{\,0}s_1\vec a^{\,1}s_2\vec a^{\,2}\cdots$ starts at $s_0=s_{\mathit{init}}$ with $\delta(s_k,\vec a^{\,k})=s_{k+1}$ and $\vec a^{\,k}\in\mathit{Av}(s_k)$ for every $k$; its trace is $\lambda(\pi)=\lambda(s_0)\lambda(s_1)\lambda(s_2)\cdots$. A pure strategy for player $i$ is a function $\sigma_i:(S\cdot\vec{\mathit{Act}})^*S\rightarrow\mathit{Act}_i$ with $\sigma_i(h)\in\mathit{Av}_i(\mathsf{last}(h))$. As in EVE \cite{gutierrez2020automated}, a finite-memory strategy is one realised by a deterministic finite-state transducer, which updates its memory after observing the action profile. All strategies in this paper are pure. A profile $\vec\sigma=(\sigma_i)_{i\in N}$ induces a unique play $\pi(\vec\sigma)$, and $(\tau_i,\vec\sigma_{-i})$ denotes the profile obtained from $\vec\sigma$ by replacing only $\sigma_i$ with $\tau_i$.

\paragraph{Temporal objectives.}
Goals and specifications are written in  Linear Temporal Logic (LTL) or in its General Reactivity of rank 1 (GR(1)) fragment \cite{pnueli1977temporal,piterman2006reactive}. We write $\mathbf{G}$ for ``globally'' and $\mathbf{F}$ for ``eventually'', so $\mathbf{G}\mathbf{F}\psi$ holds iff $\psi$ holds infinitely often. We use the recurrence fragment of GR(1),
\[
\bigwedge_a \mathbf{G}\mathbf{F}\,\alpha_a
\;\rightarrow\;
\bigwedge_g \mathbf{G}\mathbf{F}\,\beta_g ,
\]
where each $\alpha_a$ and $\beta_g$ is propositional; initial and transition constraints are represented directly in the arena. Satisfaction is standard LTL satisfaction, and a vacuously true implication is winning.

\paragraph{Payoffs and Nash equilibrium.}
Payoffs are Boolean: $\mathit{pay}_i(\pi)=1$ if $\lambda(\pi)\models\gamma_i$ and $0$ otherwise, with $\mathit{pay}_i(\vec\sigma)=\mathit{pay}_i(\pi(\vec\sigma))$. The winners and losers of $\pi$ are
\[
\begin{aligned}
\mathit{Win}(\pi)&=\{\,i\in N\mid \mathit{pay}_i(\pi)=1\,\},\\
\mathit{Lose}(\pi)&=N\setminus\mathit{Win}(\pi),
\end{aligned}
\]
and the characteristic vector of $\mathit{Win}(\pi)$ is the Boolean payoff vector of $\pi$. A profile $\vec\sigma$ is a \emph{Nash equilibrium} \cite{nash1950equilibrium}, written $\vec\sigma\in\mathit{NE}(G)$, if no unilateral deviation raises a payoff:
\[
\forall i\in N,\ \forall\tau_i:\quad
\mathit{pay}_i(\vec\sigma)\geq \mathit{pay}_i\bigl((\tau_i,\vec\sigma_{-i})\bigr).
\]
Since payoffs are Boolean, this condition says that no player whose goal is unsatisfied can satisfy it by deviating, that is,
\[
\lambda(\pi((\tau_i,\vec\sigma_{-i})))\models\gamma_i
\;\Rightarrow\;
\lambda(\pi(\vec\sigma))\models\gamma_i
\]
for every $i$ and $\tau_i$.

\begin{definition}[\textsc{E-Nash} and CRS]
\label{def:enash}
Given a game $G$ and a specification $\varphi$, \textsc{E-Nash} \cite{wooldridge2016rv} asks whether there exists $\vec\sigma\in\mathit{NE}(G)$ such that $\lambda(\pi(\vec\sigma))\models\varphi$. \emph{Cooperative Rational Synthesis} (CRS) is the \textsc{E-Nash} instance in which $\varphi$ is the system objective.
\end{definition}

We therefore read a CRS witness as a synthesised profile that achieves $\varphi$, rather than as a certificate that some external property holds.\footnote{In the standard CRS interpretation, the distinguished controller has objective $\varphi$ and only the other players are required not to deviate. Once $\varphi$ holds, the controller already receives its maximal Boolean payoff, so the \textsc{E-Nash} formulation coincides with the cooperative one \cite{fisman2010rational,kupferman2016synthesis}.} We focus on \textsc{E-Nash}, which corresponds directly to CRS under Boolean payoffs, and leave the other rational-verification queries aside.

\paragraph{Lassos and acceptance.}
Our witnesses are ultimately periodic plays. A \emph{lasso} $\pi=uv^\omega$ has a finite prefix path $u$ and a non-empty cycle $v$; we measure its size by the number of transitions in this representation, $|\pi|=|u|+|v|$, and its winner set is $\mathit{Win}(\pi)$. The construction uses standard acceptance conditions on the set $\mathit{Inf}(\pi)$ of states visited infinitely often: a parity condition with priority map $\Omega$ is satisfied if $\min\Omega(\mathit{Inf}(\pi))$ is even; a single Streett pair $(E,C)$ if $\mathit{Inf}(\pi)\cap E=\emptyset$ or $\mathit{Inf}(\pi)\cap C\neq\emptyset$; and the dual single Rabin pair $(E,C)$ if $\mathit{Inf}(\pi)\cap E\neq\emptyset$ and $\mathit{Inf}(\pi)\cap C=\emptyset$. A winner set $W\subseteq N$ fixes the Boolean payoff vector of the outcome we look for, and the next section makes precise which product lassos we minimise over.

\section{Minimal Rational Synthesis}

We now define MRS. Intuitively, MRS restricts the product to punishing-secure states and transitions, and then minimises lasso length in the restricted graph. In this section, we state the problem, characterise the valid witnesses, give the algorithm, and prove its correctness.

\subsection{The MRS Problem}

Fix the \textsc{E-Nash}/CRS specification $\varphi$ and a winner set $W\subseteq N$, equivalently a Boolean payoff vector. The decision procedure induces a finite graph
\[
H_W=(Q_W,q_W^0,E_W,\mathrm{Acc}_W),
\]
the \emph{product}, whose states $q=(s,m)$ pair an arena state $s$ with a component $m$ that records the states of the automata for the goals and the specification and of the GR(1) monitors. Each edge $(q,\vec a,q')\in E_W$ is labelled by the action profile $\vec a$ that moves both the arena and $m$. The arena, together with the automata needed for punishment (those for the losers' goals and the GR(1) monitors), forms the \emph{punishment product} $P_W$, which is deterministic; we write $Q_W^P$ for its states, $\delta_P$ for its transition function, and $\rho:Q_W\to Q_W^P$ for the projection of a product state onto it. Note that the specification automaton may be nondeterministic (a generalised B\"uchi automaton in GR(1)--LTL), and is therefore not part of $P_W$; for this reason, we define all punishing-secure notions on $Q_W^P$ through $\rho$, so that they never require a unique successor of $q$. Let $\mathrm{proj}$ map a product run to its arena play by dropping $m$. Since $H_W$ has no $\varepsilon$-transitions and no transitions that move only the automata, each product edge projects to exactly one arena transition, and projection preserves the number of edges of a lasso.

The acceptance condition $\mathrm{Acc}_W$ encodes the payoff vector $W$ together with the specification: every $i\in W$ satisfies $\gamma_i$, every $\ell\in N\setminus W$ violates $\gamma_\ell$, and the specification holds on the projected outcome. The accepting lassos of $H_W$ thus represent outcomes with exactly the winners in $W$. The construction of $H_W$ depends on the setting: LTL--LTL uses the automata and parity games of EVE, while GR(1)--LTL and GR(1)--GR(1) use GR(1) monitors and punishment games directly, without translating them into LTL automata \cite{gutierrez2020automated,gutierrez2023complexity}.

These accepting lassos, however, need not be equilibrium outcomes; MRS therefore restricts $H_W$ to the punishing-secure product $\widehat{H}_W$, defined next, and minimises lasso length there. The length of a product lasso $\eta=\mu\nu^\omega$ is its number of edges, $|\eta|=|\mu|+|\nu|$, rather than the size of a strategy; since projection preserves the number of edges, this is also the length of the projected outcome.

\subsection{Punishing-Secure Witnesses}

For a winner set $W$, let $L_W=N\setminus W$ be the losing players. Each player in $L_W$ must remain punishable after any unilateral deviation. For each loser $\ell\in L_W$, the construction computes the \emph{punishment region} $\mathrm{Pun}_\ell$, that is, the states of $P_W$ from which the other players have a strategy ensuring that $\gamma_\ell$ is violated, whatever $\ell$ does. In LTL--LTL, these regions are computed with the parity games underlying EVE; in the GR(1) settings, they are computed with one-pair Streett punishment games, using the standard duality with one-pair Rabin games, and each $\mathrm{Pun}_\ell$ can be computed in time polynomial in the sizes of the arena and the monitors \cite{piterman2006rabin,gutierrez2023complexity}. A transition of $H_W$ is then kept only if no alternative action of a loser can take the play out of that loser's punishment region, as formalised in Definition~\ref{def:secure} below.

For a finite graph $H$ with an acceptance condition, we write $\mathcal{L}(H)$ for the set of its accepting lassos $\eta=\mu\nu^\omega$.

\begin{figure}[t]
\centering
\begin{tikzpicture}[
  >=Latex,
  node distance=17mm,
  mystate/.style={circle, draw=black!60, thick, minimum size=8mm, inner sep=1pt, font=\small},
  lab/.style={font=\scriptsize},
  piedge/.style={->, very thick},
  idle/.style={->, draw=black!40, densely dotted, thick},
  hatedge/.style={->, thin, densely dashed},
  dev/.style={->, draw=red!70!black, thick, dash dot}
]
\node[mystate] (s0) {$s_0$};
\node[mystate, right=of s0] (s1) {$s_1$};
\node[mystate, right=of s1] (s2) {$s_2$};
\node[mystate, below=of s1] (s4) {$s_4$};

\path[piedge]
  (s0) edge[bend left] node[lab,above]{$(a_1,\bar a_2)$} (s1)
  (s1) edge[bend left] node[lab,above]{$(\bar a_1,a_2)$} (s2)
  (s2) edge[bend left] node[lab,below]{$(a_1,\bar a_2)$} (s1);
\path[hatedge] (s1) edge[bend left] node[lab,below]{$(a_1,a_2)$} (s0);
\path[idle] (s0) edge[loop above] node[lab,black]{$(a_1,a_2)$} (s0);
\path[dev] (s1) edge node[lab,right]{$(a_1,\bar a_2)$} (s4);
\path[->, thick] (s4) edge[loop below] node[lab]{$\top$} (s4);
\end{tikzpicture}
\caption{Part of the client--server arena, showing only the states and transitions used in Example~\ref{ex:client-server} (the state $s_3$, in which client~1 is served forever, does not arise). Thick edges form $\pi$; the grey dotted self-loop is the redundant transition in $\pi'$; the thin dashed edge is $\widehat\pi$'s $s_1\to s_0$; and the dash-dotted deviation from $s_1$ reaches the absorbing state $s_4$. Here $\top$ denotes any action profile.}
\label{fig:client-server}
\end{figure}
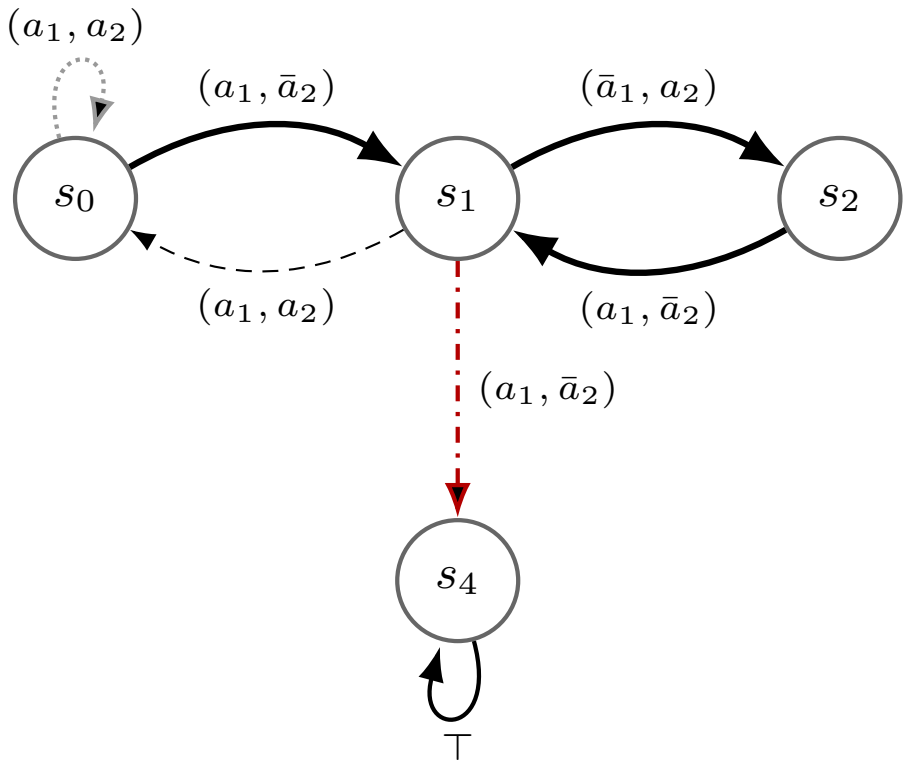

\begin{example}[Client--server]
\label{ex:client-server}
Consider the two-client client--server game in Figure~\ref{fig:client-server} (adapted from \cite{gutierrez2017reasoning}; the full arena is in the supplementary material). This is a toy example: its service rule is unusual, and we use it only to illustrate equilibrium reasoning and witness minimisation, rather than realistic scheduling. Each client $i$ either requests service ($a_i$) or not ($\bar a_i$). The server grants a lone request, denies simultaneous requests, and, if one client requests twice consecutively while the other remains silent, grants the silent client indefinitely. State $s_0$ is idle; states $s_i$ and $s_{i+2}$ indicate that client $i$ is served, with $s_3$ and $s_4$ the states in which a client is served forever (only $s_4$ arises in the example). The objectives are
\[
\gamma_i=\mathbf{G}\mathbf{F}(s_i\vee s_{i+2}),
\qquad
\varphi=\neg\mathbf{G}\,s_0.
\]

\emph{Minimising a valid witness ($W=\{1,2\}$).}
Both
\[
\pi=s_0(s_1s_2)^\omega
\quad\text{and}\quad
\pi'=s_0s_0(s_1s_2)^\omega
\]
satisfy $\varphi$ and have exactly the winners in $W=\{1,2\}$. Since both clients are winners, any profile inducing either outcome is a Nash equilibrium: no player can improve on payoff $1$. Counting edges, $|\pi|=3<4=|\pi'|$. Moreover, any witness with these winners must visit a service state of each client infinitely often, so no lasso of length less than $3$ suffices. Hence $\pi$ is a shortest MRS witness, whereas $\pi'$ contains an unnecessary idle transition.

\emph{Accepting lassos need not be witnesses ($W=\{1\}$).}
The lasso
\[
\widehat\pi=(s_0s_1)^\omega,
\qquad |\widehat\pi|=2,
\]
satisfies $\varphi$ and has exactly the winners in $W=\{1\}$, but is not an equilibrium witness. Along $\widehat\pi$, the edge $s_0\to s_1$ is taken under $(a_1,\bar a_2)$, while $s_1\to s_0$ is taken under $(a_1,a_2)$. At $s_1$, client~2 can deviate by remaining silent. The resulting action profile $(a_1,\bar a_2)$ leads to $s_4$, yielding $s_0s_1s_4^\omega$, on which $\gamma_2$ holds. Since $s_4\notin\mathrm{Pun}_2$, the edge $s_1\xrightarrow{(a_1,a_2)}s_0$ is not punishing-secure for client~2. Consequently, $\widehat\pi$ is removed from $\widehat H_{\{1\}}$.

MRS treats both winner sets in two stages. \emph{Stage~1 (punishment)} computes, for every loser $\ell$, the punishment region $\mathrm{Pun}_\ell$, and keeps only edges on which no alternative action of $\ell$ leaves it. For $W=\{1\}$ the only loser is client~2, and $\mathrm{Pun}_2$ contains no product state over $s_4$, since there client~2 is served forever whatever client~1 does. The edge $s_1\xrightarrow{(a_1,a_2)}s_0$ fails the test, because client~2 can play $\bar a_2$ instead and reach $s_4$; so $\widehat\pi$ is removed before any search starts. For $W=\{1,2\}$ there are no losers to punish. \emph{Stage~2 (shortest lasso)} searches the remaining graph for a shortest lasso that satisfies $\varphi$ and has exactly the winners in $W$; for $W=\{1,2\}$ it returns $\pi$, of length~3, and never $\pi'$.
\end{example}

The two parts of the example also explain why MRS takes the winner set $W$ as input. Lassos with different winner sets represent different payoff vectors, so comparing their lengths would mix witness minimisation with a preference over which players win. MRS therefore fixes $W$, removes the lassos that no equilibrium can sustain, and then minimises length among the remaining ones.

\begin{definition}[Punishing-secure product]
\label{def:secure}
Fix a winner set $W\subseteq N$ and let $L_W=N\setminus W$. For each $\ell\in L_W$, let $\mathrm{Pun}_\ell\subseteq Q_W^P$ be the winning region of the coalition $N\setminus\{\ell\}$ for the objective $\neg\gamma_\ell$ in the punishment product $P_W$. An edge $e=(q,\vec a,q')\in E_W$, where $s$ is the arena component of $q$, is \emph{punishing-secure} for $\ell$ \cite{gutierrez2020automated}, written $e\in\mathit{Sec}_\ell$, if
\[
\forall\,a'_\ell\in\mathit{Av}_\ell(s):\quad
\delta_P\bigl(\rho(q),(\vec a_{-\ell},a'_\ell)\bigr)\in\mathrm{Pun}_\ell .
\]
The \emph{punishing-secure product} is
\[
\widehat{H}_W=(\widehat{Q}_W,q_W^0,\widehat{E}_W,\mathrm{Acc}_W),
\]
where
\[
\widehat{Q}_W=\Bigl\{q\in Q_W \;\Big|\; \rho(q)\in\!\!\bigcap_{\ell\in L_W}\!\!\mathrm{Pun}_\ell\Bigr\},
\]
\[
\begin{aligned}
\widehat{E}_W=\{e=(q,\vec a,q')\in E_W \mid{}&
q,q'\in\widehat{Q}_W \text{ and}\\
&e\in\!\!\bigcap_{\ell\in L_W}\!\!\mathit{Sec}_\ell\}.
\end{aligned}
\]
\end{definition}

Thus $\widehat{H}_W$ is a subgraph of $H_W$ with the same initial state and acceptance condition, and every lasso of $\widehat{H}_W$ is punishing-secure; if $q_W^0\notin\widehat{Q}_W$ then $\mathcal{L}(\widehat{H}_W)=\emptyset$ and no witness exists for this winner set. Observe that security is checked on the punishment product through $\rho$, rather than on $H_W$ itself. This has two consequences: the condition does not depend on the specification automaton, which may be nondeterministic, and it is evaluated after the losers' automata have read the deviating step, so that a deviation which changes the state of a loser's automaton is still punished. In this sense, the construction lifts EVE's punishing-secure characterisation from arena states to the punishment product.

\begin{definition}[Minimal Rational Synthesis]
\label{def:mrs}
Given a game $G=(A,(\gamma_i)_{i\in N})$, an \textsc{E-Nash}/CRS specification $\varphi$, and a winner set $W\subseteq N$ inducing the punishing-secure product $\widehat{H}_W$, the Minimal Rational Synthesis output problem, \textsc{MRS-Out}, is to return a lasso $\eta^\star\in\mathcal{L}(\widehat{H}_W)$ with
\[
|\eta^\star|=\min\{\,|\eta|\mid \eta\in\mathcal{L}(\widehat{H}_W)\,\},
\]
or to report that $\mathcal{L}(\widehat{H}_W)=\emptyset$. The projected play $\pi^\star=\mathrm{proj}(\eta^\star)$ is the corresponding \emph{MRS witness}.
\end{definition}

\begin{definition}[Decision and value variants]
\label{def:mrs-dv}
\textsc{MRS-D} additionally takes a binary bound $k$ and asks whether some $\eta\in\mathcal{L}(\widehat{H}_W)$ has $|\eta|\le k$. \textsc{MRS-Val} asks for the optimum length $\min\{\,|\eta|\mid \eta\in\mathcal{L}(\widehat{H}_W)\,\}$, with value $\infty$ when $\mathcal{L}(\widehat{H}_W)=\emptyset$.
\end{definition}

Note that the winner set $W$ is fixed before minimisation, that the optimisation ranges over product lassos, and that length is measured in edges. By Theorem~\ref{thm:correctness} below, every accepting lasso of $\widehat{H}_W$ projects to an outcome that satisfies $\varphi$, has exactly the winners in $W$, and can be sustained by a finite-memory Nash equilibrium; \textsc{MRS-Out} therefore optimises over equilibrium witnesses.

\begin{remark}
\label{rem:product-relative}
Minimality is relative to the chosen product construction, such as EVE's \emph{standard} product or the \emph{compact} product that MRS builds from reduced automata: language-equivalent automata or monitors may induce different product lassos and therefore different optimum lengths. This does not affect correctness.
In particular, $\pi^\star$ need not be a shortest equilibrium outcome in the arena itself: closing a loop in the product may require the arena cycle to be traversed more than once, until the automaton states also repeat.
\end{remark}

\subsection{The MRS Algorithm}

Algorithm~\ref{alg:mrs} gives the MRS procedure: it constructs $H_W$, restricts it to $\widehat{H}_W$, and returns a shortest accepting lasso of the restricted graph. We analyse its cost in the next section; the implementation uses a different exact lasso procedure for each setting.

\begin{algorithm}[h]
\caption{Minimal Rational Synthesis (MRS)}
\label{alg:mrs}
\begin{algorithmic}[1]
\REQUIRE game $G=(A,(\gamma_i)_{i\in N})$, objective $\varphi$, winner set $W\subseteq N$
\ENSURE a shortest lasso $\eta^\star\in\mathcal{L}(\widehat{H}_W)$, or $\bot$ if none exists
\STATE $L_W\gets N\setminus W$
\STATE $H_W=(Q_W,q_W^0,E_W,\mathrm{Acc}_W)\gets$ product of $A$ with automata or monitors for $\varphi$, $\gamma_i$ ($i\in W$) and $\neg\gamma_\ell$ ($\ell\in L_W$)
\STATE $P_W\gets$ punishment product of $A$ with the monitors for $\gamma_\ell$, $\ell\in L_W$
\FORALL{$\ell\in L_W$}
\STATE $\mathrm{Pun}_\ell\gets$ winning region of $N\setminus\{\ell\}$ for $\neg\gamma_\ell$ in $P_W$
\ENDFOR
\STATE $\widehat{Q}_W\gets\{q\in Q_W\mid \rho(q)\in\mathrm{Pun}_\ell\text{ for all }\ell\in L_W\}$
\IF{$q_W^0\notin\widehat{Q}_W$}
\RETURN $\bot$
\ENDIF
\STATE $\widehat{E}_W\gets\emptyset$
\FORALL{$e=(q,\vec a,q')\in E_W$ with $q,q'\in\widehat{Q}_W$, where $s$ is the arena state of $q$}
\IF{$\delta_P(\rho(q),(\vec a_{-\ell},a'_\ell))\in\mathrm{Pun}_\ell$ for all $\ell\in L_W$ and all $a'_\ell\in\mathit{Av}_\ell(s)$}
\STATE $\widehat{E}_W\gets\widehat{E}_W\cup\{e\}$
\ENDIF
\ENDFOR
\STATE $\widehat{H}_W\gets(\widehat{Q}_W,q_W^0,\widehat{E}_W,\mathrm{Acc}_W)$
\STATE $\eta^\star\gets\textsc{ShortestLasso}(\widehat{H}_W)$ \COMMENT{fragment-specific; $\bot$ if $\mathcal{L}(\widehat{H}_W)=\emptyset$}
\RETURN $\eta^\star$
\end{algorithmic}
\end{algorithm}

\subsection{Correctness}

We now show that Algorithm~\ref{alg:mrs} is correct, and that its output is shortest with respect to the constructed product. Intuitively, the players follow the returned lasso, and the punishing-secure restriction guarantees that any deviation can be punished; we sketch the argument here and give the full construction in the supplementary material. By the punishing-secure characterisation underlying EVE \cite{gutierrez2020automated}, the accepting lassos of $\widehat{H}_W$ are precisely the accepting product lassos that can be sustained in this way.

\begin{theorem}[Correctness and minimality]
\label{thm:correctness}
If Algorithm~\ref{alg:mrs} returns $\eta^\star$, then $\pi^\star=\mathrm{proj}(\eta^\star)$ is the outcome of a finite-memory Nash equilibrium that satisfies $\varphi$ and has exactly the winners in $W$, and
\[
|\eta^\star|=\min\{\,|\eta|\mid \eta\in\mathcal{L}(\widehat{H}_W)\,\}.
\]
If the algorithm reports no witness, then $\mathcal{L}(\widehat{H}_W)=\emptyset$.
\end{theorem}

\begin{proof}[Proof sketch]
The profile replays $\eta^\star$: while nobody deviates, each player plays its own action in the action profile labelling the current edge, tracing $\pi^\star$; since $\eta^\star$ is accepted, the winners in $W$ meet their goals and the losers do not. A Nash equilibrium need only resist one deviator at a time, and a winner already has payoff $1$. If a loser $\ell$ deviates, the first step at which the action profile differs from the prescribed one identifies $\ell$, since every player observes the action profile, and because $\eta^\star$ survived the restriction, the current edge is punishing-secure for $\ell$: every reply keeps its punishment component $\rho(\cdot)$ in $\mathrm{Pun}_\ell$, from which the coalition follows a punishment strategy forcing $\neg\gamma_\ell$. When the specification automaton is nondeterministic, the lasso fixes one accepting automaton run; punishment depends only on the deterministic punishment projection $\rho$. The profile stores its position on $\eta^\star$ and, after a deviation, the finite memory of the selected punishment strategy, including the relevant monitor state; hence it is finite-memory. Conversely, if an equilibrium sustains an accepting lasso, then every loser $\ell$ must remain punishable after each unilateral deviation along the lasso. Otherwise, against the continuation strategies that the equilibrium prescribes for $N\setminus\{\ell\}$, some response of $\ell$ would satisfy $\gamma_\ell$; player $\ell$ could then follow the equilibrium up to that history and switch to this response, contradicting the Nash condition. Hence the lasso's states and transitions survive the restriction, so the accepting lassos of $\widehat{H}_W$ are exactly the accepting product lassos with winners $W$ that an equilibrium can sustain. Minimality is then immediate: since $\widehat{H}_W$ is finite, the exact lasso search returns one of least length, reporting no witness precisely when $\mathcal{L}(\widehat{H}_W)=\emptyset$. The full profile construction is given in the supplementary material.
\end{proof}

\paragraph{Why lasso length.} The profile built in the proof of Theorem~\ref{thm:correctness} stores its position on the lasso. A shorter lasso therefore needs fewer memory states to follow the equilibrium outcome, and fewer positions at which punishment strategies must be specified. After a unilateral deviation, the other players switch to punishment, so the total memory of the profile also depends on these punishment strategies, which MRS does not minimise.

\section{Complexity}

\providecommand{\FPNP}{$\mathrm{FP}^{\mathrm{NP}}$}
\providecommand{\FPNPlog}{$\mathrm{FP}^{\mathrm{NP}[\log]}$}

We analyse MRS under metric reductions \cite{krentel1988optimization,wagner1990bounded}. All complexity bounds are measured in the size of the induced explicit arena; we therefore treat a CGS or RMG as a representation of the game $G$ from the preliminaries. We say that the output problem \textsc{MRS-Out} is $C$-complete if deciding existence is $C$-hard and a shortest witness can be computed within the time bound of $C$. Our bounds show that minimising the witness has the same complexity as deciding \textsc{E-Nash}/CRS in LTL--LTL and GR(1)--LTL, whereas in GR(1)--GR(1) the additional hardness comes from finding a shortest loop that meets several recurrence requirements. The reason is that punishment does not enter the acceptance condition. A naive encoding would add one acceptance condition for each goal and for each punishment requirement, and finding a shortest lasso for such conditions can be far harder than checking emptiness \cite{ehlers2010short,ehlers2019hard}; in MRS, by contrast, punishment only restricts the product graph. What remains is to find a shortest accepting lasso in $\widehat{H}_W$, which takes polynomial time for a single B\"uchi condition, but can be \textsc{NP}-hard for richer conditions such as generalised B\"uchi.

\begin{theorem}[Complexity of LTL--LTL MRS]
\label{thm:complexity-ltl-ltl}
For MRS instances with LTL player goals and an LTL specification, \textsc{MRS-D} is in $2\textsc{EXPTIME}$ and \textsc{MRS-Out} is $2\textsc{EXPTIME}$-complete.
\end{theorem}

\begin{proof}[Proof sketch]
Conjoin the specification and the payoff vector into one LTL formula $\theta_W=\varphi\wedge\bigwedge_{i\in W}\gamma_i\wedge\bigwedge_{\ell\notin W}\neg\gamma_\ell$ and translate it into a nondeterministic B\"uchi automaton, since acceptance of the proposed outcome is existential; punishment uses a deterministic parity automaton for each loser's own objective and only restricts the graph. The loser-specific deterministic automata are doubly exponential and dominate, and after restriction $\widehat{H}_W$ carries a single B\"uchi condition, for which a shortest accepting lasso is computable in polynomial time \cite{ehlers2010short}, i.e.\ within doubly exponential time overall. For hardness, reduce from LTL realisability using one losing player $\ell$: setting $\gamma_\ell=\neg\psi$ and $W=N\setminus\{\ell\}$ makes a punishing-secure witness exist iff $\psi$ is realisable; since \textsc{MRS-Out} decides existence it is $2\textsc{EXPTIME}$-hard. This bound does not transfer to the bounded problem \textsc{MRS-D}, because a shortest witness can be doubly exponentially long, so no polynomially encoded $k$ makes \textsc{MRS-D} express mere existence; \textsc{MRS-D} is nonetheless in $2\textsc{EXPTIME}$, since the optimum can be computed and compared against $k$ within that bound. The full proof is in the supplementary material.
\end{proof}

\begin{theorem}[Complexity of GR(1)--LTL MRS]
\label{thm:complexity-gr1-ltl}
For MRS instances with GR(1) player goals and an LTL specification, \textsc{MRS-D} is $\textsc{PSPACE}$-complete, even when the bound $k$ is encoded in binary. The search problem \textsc{MRS-Out} is solvable in polynomial space and exponential time; exponential time may be unavoidable, because a shortest witness can have exponential length.
\end{theorem}

\begin{proof}[Proof sketch]
The GR(1) goals use polynomial-size recurrence monitors and polynomial-time punishment games, so only the LTL specification is expensive; an on-the-fly nondeterministic procedure guesses the lasso one step at a time, storing only polynomially much information (arena and monitor states, a tableau state of the specification, a binary length counter, and one bit for each recurrence requirement met on the loop), which gives \textsc{PSPACE} by Savitch's theorem. Hardness is already existential LTL model checking at $W=N$ (tautological goals, vacuous punishment), matching \textsc{PSPACE}-complete GR(1)--LTL rational verification \cite{gutierrez2023complexity}. The search may still take exponential time; this upper bound is unavoidable in general, since the output witness itself may have exponential length (Proposition~\ref{prop:exp-witness}, supplementary material). The full proof is in the supplementary material.
\end{proof}

Unlike in the previous two settings, the hardness of GR(1)--GR(1) does not come from LTL determinisation: the construction is polynomial, but finding a shortest lasso is itself \textsc{NP}-hard, because the loop must meet several recurrence requirements.

\begin{theorem}[Complexity of GR(1)--GR(1) MRS]
\label{thm:complexity-gr1-gr1}
For MRS instances with GR(1) player goals and a GR(1) specification, \textsc{MRS-D} is $\textsc{NP}$-complete. The value problem \textsc{MRS-Val} is \FPNPlog{}-complete, and the search problem \textsc{MRS-Out} is in \FPNP{} and is \FPNPlog{}-hard.
\end{theorem}

\begin{proof}[Proof sketch]
The product is polynomial, and a lasso of polynomial length, together with the way in which each GR(1) formula is satisfied or violated on it, can be guessed and checked in polynomial time. Indeed, once these choices are fixed, with $r$ recurrence requirements over an $n$-state graph, any accepting lasso can be replaced by one with a simple prefix of length at most $n-1$ and a loop of length $O(rn)$ that visits one state for each requirement; such a lasso, together with these choices, is an \textsc{NP} certificate. Hardness, and the matching \FPNPlog{} bounds, follow by reducing Minimum Set Cover \cite{karp1972reducibility}: give each element $e_i$ a player with goal $\mathbf{G}\mathbf{F}\,p_i$ and one state per set, so an accepted loop must cover $U$ and the shortest accepted lasso has length one more than the minimum cover. Binary search over the $\textsc{NP}$ oracle then computes the optimum (\FPNPlog{}) and self-reduction reconstructs a witness (\FPNP{}). The full proof is in the supplementary material.
\end{proof}

The three lower bounds have different sources: the LTL--LTL bound comes from the punishment game (an LTL game), the GR(1)--LTL bound from existential model checking of the LTL specification, and the GR(1)--GR(1) bound from finding a shortest loop that meets several recurrence requirements. The known fixed-parameter tractability of GR(1)--GR(1) rational verification therefore concerns existence only, and not this optimisation \cite{gutierrez2023complexity}. The results are summarised in Table~\ref{tab:complexity}.

\section{Implementation}

We implemented MRS as an EVE extension for \textsc{E-Nash} and CRS. For an unrestricted CRS instance, EVE first enumerates winner sets using its existing policy and selects the first feasible set $W$. MRS then keeps this $W$: it builds $H_W$, computes the punishment regions of the losers $N\setminus W$, removes the transitions that are not punishing-secure, and returns a shortest accepting lasso of $\widehat{H}_W$. The implementation thus follows the architecture of EVE, but replaces its heuristic witness extraction with exact optimisation \cite{gutierrez2020automated}. GR(1) formulae are handled directly by recurrence monitors, rather than by LTL determinisation: in GR(1)--LTL for the players' goals, and in GR(1)--GR(1) for both the goals and the specification. Punishment regions and punishing-secure transitions are computed before the lasso search, using the parity games of EVE for LTL goals and Streett/Rabin games for GR(1) goals. Acceptance always enforces the exact payoff vector and specification, while punishment is computed against each loser's own objective. The final step uses the exact procedure for each setting summarised below.

\begin{table}[ht]
\centering
\small
\begin{tabular}{ll}
\toprule
Setting & Exact lasso procedure \\
\midrule
LTL--LTL & shortest B\"uchi-lasso search \\
GR(1)--LTL & breadth-first fair-lasso search \\
GR(1)--GR(1) & MaxSAT (RC2) \\
\bottomrule
\end{tabular}
\end{table}

The implementation outputs the finite outcome lasso. Theorem~\ref{thm:correctness} shows how this lasso can be extended with punishment strategies to a finite-memory Nash-equilibrium profile; the implementation does not necessarily output the strategies off the lasso. The architecture, the procedure for each setting, the software dependencies, and the lasso encodings are described in the supplementary material.

\section{Evaluation}

Our evaluation is designed to answer three questions. \textbf{RQ1:} for a fixed winner set, does MRS return shorter witnesses than EVE's standard extractor? \textbf{RQ2:} for the same winner set and the same restricted graph, do the MRS searches return the same optimum as the compact baseline? \textbf{RQ3:} how do the MRS procedures scale as the number of players or the size of the specification grows?

\begin{table*}[ht]
\centering
\scriptsize
\setlength{\tabcolsep}{1.4pt}
\resizebox{\textwidth}{!}{%
\begin{tabular}{l|c|c|c|ccc|cc|cc|ccc|ccc}
\multirow{2}{*}{Experiment} & \multirow{2}{*}{Case} & \multirow{2}{*}{Arena} & \multirow{2}{*}{$|W|$} & \multicolumn{3}{c|}{Runtime (seconds)} & \multicolumn{2}{c|}{Product Graph} & \multicolumn{2}{c|}{$\widehat{H}_W$} & \multicolumn{3}{c|}{Witness Graph} & \multicolumn{3}{c}{Lasso} \\
\cline{5-7} \cline{8-9} \cline{10-11} \cline{12-14} \cline{15-17}
 & & & & EVE & Baseline & MRS & Std. & Compact & Std. & Compact & EVE & Baseline & MRS & EVE & Baseline & MRS \\
\hline
client-server (2) & LTL--LTL & 5/20 & 2 & 0.473 & 0.456 & \textbf{0.429} & 13/52 & \textbf{5/20} & 10/30 & \textbf{4/10} & 4/4 & 3/3 & \textbf{3/3} & 4 & 3 & \textbf{3} \\
gossip-protocol6 (6) & LTL--LTL & 64/729 & 6 & 53.622 & 0.696 & \textbf{0.6} & 916/17072 & \textbf{65/730} & 916/17071 & \textbf{65/723} & 4/4 & 3/3 & \textbf{3/3} & 4 & 3 & \textbf{3} \\
gifford5 (5) & LTL--LTL & 6/112 & 5 & 0.6 & 176.004 & \textbf{0.434} & 11/272 & 11/272 & 11/272 & 11/272 & 11/21 & 11/21 & 21/21 & 21 & 21 & 21 \\
bisim-ne7 (7) & LTL--LTL & 24/384 & 1 & 0.72 & 598.031 & \textbf{0.641} & 63/1008 & \textbf{53/848} & 10/144 & 10/144 & 8/8 & 8/8 & 8/8 & 8 & 8 & 8 \\
hospital-triage (3) & GR(1)--LTL & 7/56 & 3 & 0.446 & 0.459 & \textbf{0.43} & 46/368 & 46/368 & 46/368 & 46/368 & 8/11 & 3/3 & \textbf{3/3} & 11 & 3 & \textbf{3} \\
large-logistics (5) & GR(1)--LTL & 6/192 & 5 & 0.55 & 0.565 & \textbf{0.444} & 74/2368 & 74/2368 & 74/2368 & 74/2368 & 7/11 & 2/2 & \textbf{2/2} & 11 & 2 & \textbf{2} \\
n8 (8) & GR(1)--LTL & 9/2304 & 8 & 133.934 & 132.956 & \textbf{2.092} & 528/135168 & 528/135168 & 528/135168 & 528/135168 & 10/17 & 2/2 & \textbf{2/2} & 17 & 2 & \textbf{2} \\
warehouse-robots (3) & GR(1)--LTL & 4/32 & 3 & 0.408 & 0.431 & 0.428 & 22/176 & 22/176 & 22/176 & 22/176 & 5/7 & 2/2 & \textbf{2/2} & 7 & 2 & \textbf{2} \\
airport-gates (3) & GR(1)--GR(1) & 7/56 & 3 & 0.397 & 5.932 & 0.676 & 122/585 & 122/585 & 122/585 & 122/585 & 14/26 & 7/10 & \textbf{7/10} & 26 & 10 & \textbf{10} \\
assembly-line (4) & GR(1)--GR(1) & 9/144 & 4 & 0.422 & \textsc{to} & 3.108 & 368/2565 & 368/2565 & 368/2565 & 368/2565 & 19/35 & $-$ & \textbf{9/13} & 35 & $-$ & \textbf{13} \\
pipeline-inspection (5) & GR(1)--GR(1) & 6/192 & 5 & 0.434 & \textsc{to} & 2.253 & 362/4988 & 362/4988 & 362/4988 & 362/4988 & 21/29 & $-$ & \textbf{6/11} & 29 & $-$ & \textbf{11} \\
n8 (8) & GR(1)--GR(1) & 9/2304 & 8 & 2.134 & \textsc{to} & 284.202 & 4210/159504 & 4210/159504 & 4210/159504 & 4210/159504 & 33/47 & $-$ & \textbf{9/17} & 47 & $-$ & \textbf{17} \\
\end{tabular}
}
\caption{MRS against EVE and the compact baseline for a fixed winner set; the baseline runs on the same punishing-secure product as MRS. Parentheses give the number of players, $|W|$ the number of winners, and runtimes are medians of ten runs with a 10 minute timeout. Every $x/y$ graph entry reports states/transitions; Lasso is the edge count $|u|+|v|$. Bold marks highlighted MRS gains or compact graph reductions.}
\label{tab:mrs-eval}
\end{table*}

\begin{figure*}[ht]
\centering
\setlength{\tabcolsep}{2pt}
\begin{tabular}{cc}
\includegraphics[width=.48\textwidth]{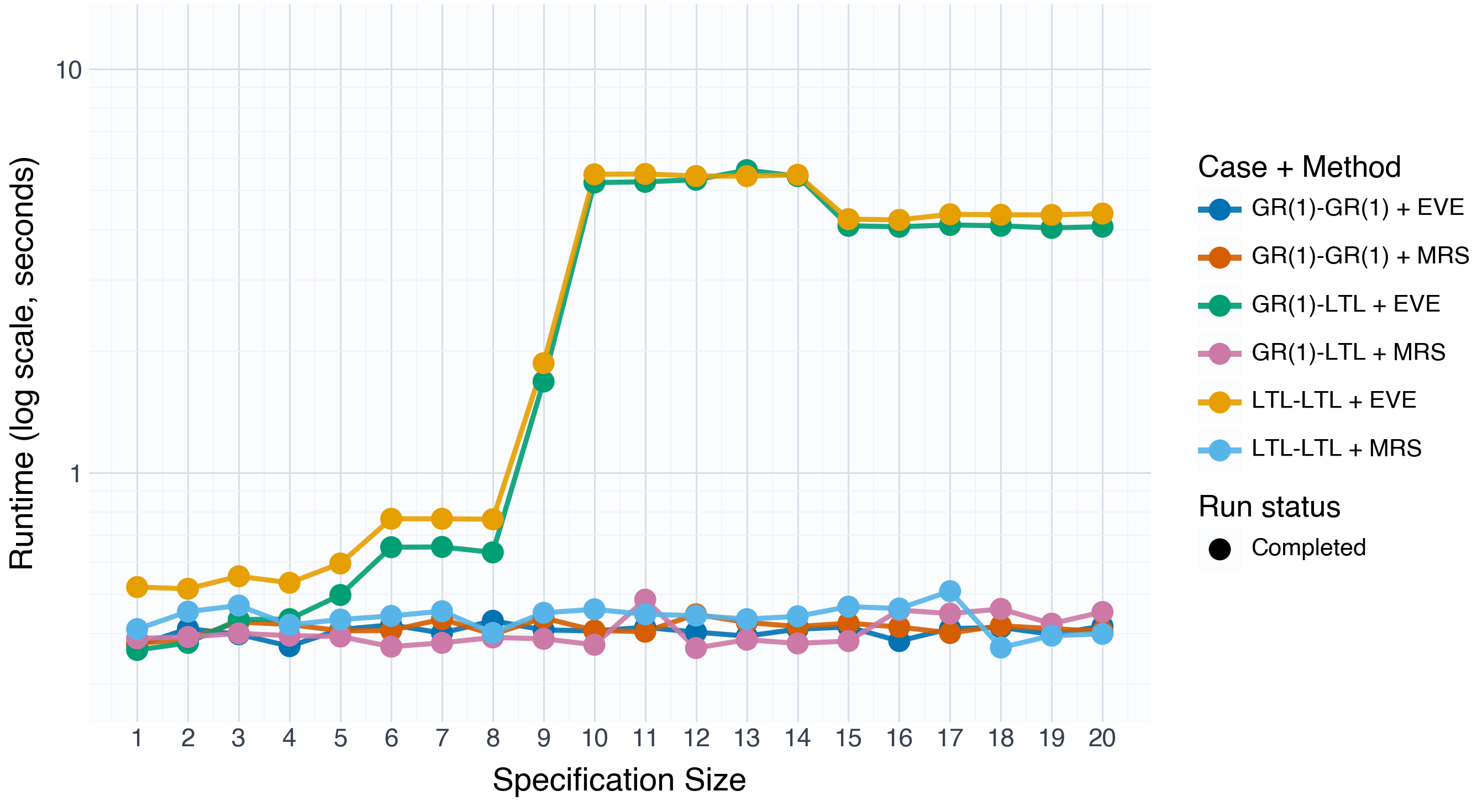} &
\includegraphics[width=.48\textwidth]{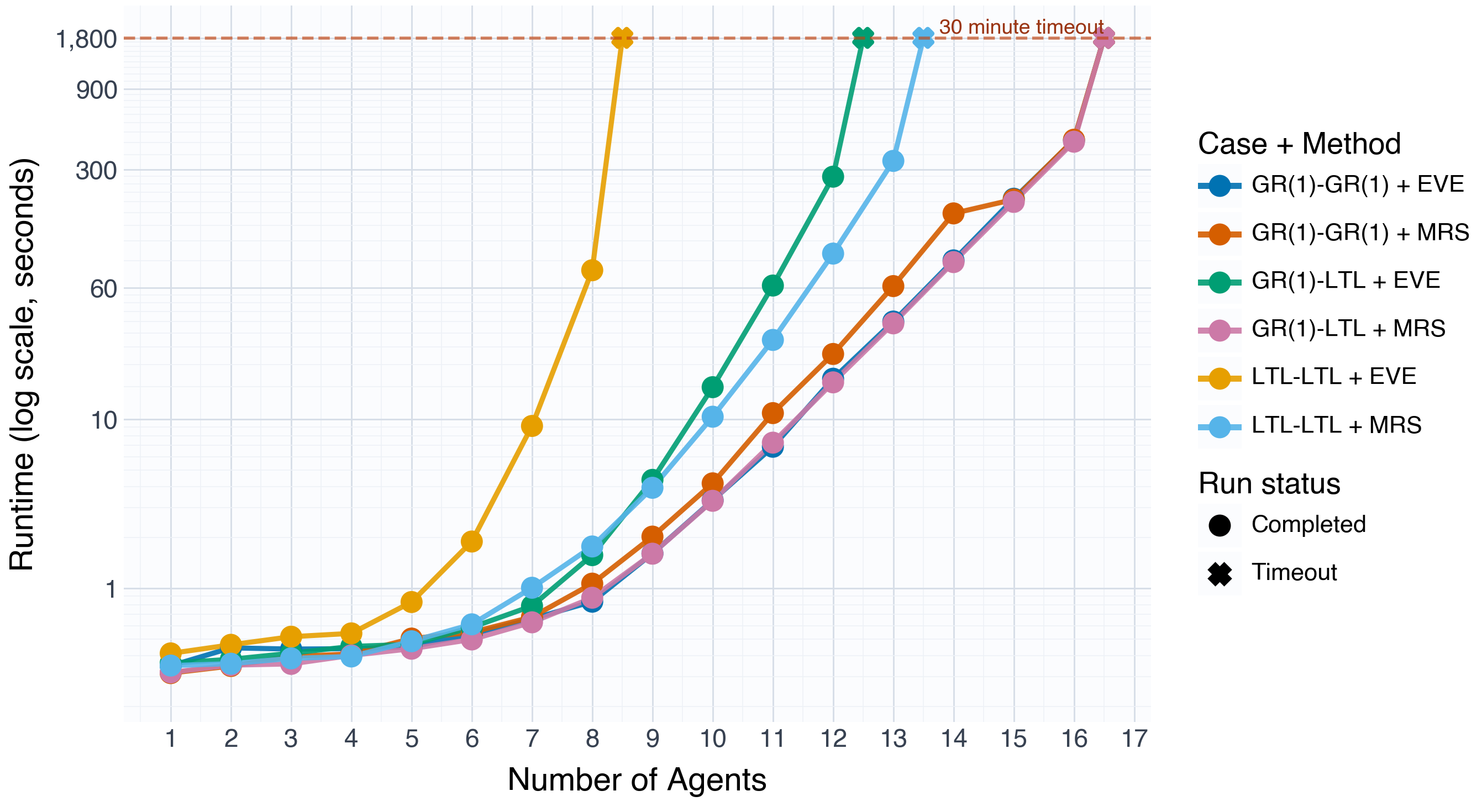}
\end{tabular}
\caption{CRS scaling on the client--server family in all three settings. Left: runtime as the specification grows, with the arena ($5/20$) and the winner set fixed. Right: runtime as the number of players grows. Log-scale wall-clock seconds; crosses mark the first 30 minute timeout.}
\label{fig:scaling}
\end{figure*}

\paragraph{Experimental setup.}
We evaluate MRS on 70 CRS instances whose answer is YES: 31 LTL--LTL, 22 GR(1)--LTL, and 17 GR(1)--GR(1). For each instance, EVE selects $W$ once, and EVE, the compact baseline and MRS are then all run with this winner set. 
We fix this winner set for a fair comparison: a different winner set means that different players achieve their goals, so fixing $W$ compares witness lengths without changing which players win. The comparison needs a witness for $W$, so every instance has answer YES.
The baseline enumerates the lassos of the same restricted product that MRS uses, so RQ2 compares search procedures rather than constructions; we also report enumeration on the standard product in the supplementary material, to measure the effect of the construction. 
Unlike LTL synthesis, rational synthesis has no widely adopted benchmark suite. We therefore combine existing EVE case studies, models inspired by real-world scenarios, and generated families that scale the number of players or the formula size (supplementary Tables~\ref{tab:full-normal}--\ref{tab:full-extreme}); full descriptions are given in the supplementary material.
All runs use Python 3.14 on a MacBook Pro M3 Max with 64GB RAM and a 10 minute timeout, and each reported runtime is the median of ten runs. MRS builds the compact product, and uses the exact procedure for each setting \cite{gastin2001fast,duretlutz2016spot,ignatiev2018pysat}; parity punishment games use PGSolver \cite{pgsolver}. Table~\ref{tab:mrs-eval} gives representative experiments; the supplementary material reports all 70.

\paragraph{Witness length (RQ1).}
MRS is never longer than EVE: it is shorter in 46/70 cases and equal in 24/70, with a 58.0\% median reduction among improved cases. It is shorter in 9/31 LTL--LTL, all 22 GR(1)--LTL, and 15/17 GR(1)--GR(1) cases, as reported in the Witness Graph columns of supplementary Tables~\ref{tab:full-normal}--\ref{tab:full-extreme}. The LTL--LTL client--server row corresponds to Example~\ref{ex:client-server}: for the same winner set, EVE extracts a length-$4$ witness such as $\pi'$, whereas MRS returns a length-$3$ witness such as $\pi$. In GR(1)--LTL, the $n8$ witness falls from 17 to 2 edges, and in GR(1)--GR(1) the assembly-line witness falls from 35 to 13.

\paragraph{Search agreement (RQ2).}
The baseline terminates on 56 of the 70 experiments, and on each of them MRS returns the same optimum length. MRS also completes the 14 experiments on which the baseline times out.

\paragraph{Effect of the product construction.}
Minimality is relative to the constructed product (Remark~\ref{rem:product-relative}). To assess how much the construction matters, we also ran exact enumeration on the standard product. Of its 56 completed runs, MRS on the compact product returns a shorter lasso in 28 and an equal one in 28. Both products recognise the same temporal language, so a shorter lasso in the compact product does not weaken the Nash requirement. This is a limited assessment of how the construction affects witness length; comparing more automata encodings is future work.

\paragraph{Optimisation cost.}
EVE and MRS solve different problems: EVE returns any witness, whereas MRS returns a shortest one for the chosen product and winner set. We therefore do not expect MRS to be faster than EVE, and in GR(1)--GR(1) it is sometimes slower. Nevertheless, MRS completes all 70 experiments and is faster than EVE on 40 of them. The runtime comparison for minimisation is the enumeration baseline: MRS matches its lengths in all 56 completed cases, is faster in 45 of them, and completes the 14 on which the baseline times out. On the GR(1)--LTL $n8$ case, the witness decreases from 17 to 2 edges and runtime from 133.934 to 2.092 seconds. Our main claim is therefore that MRS returns shorter witnesses at a practical cost, rather than that it is faster.

\paragraph{Scaling (RQ3).}
Figure~\ref{fig:scaling} compares EVE and MRS on the client--server family along the two axes of RQ3; the winner set is the one selected by EVE while EVE completes, and the set in which all players win thereafter. As the number of players grows, the compact LTL constructions allow MRS to solve larger instances: LTL--LTL EVE times out at 9 players, whereas MRS completes up to 13, and GR(1)--LTL EVE times out at 13 players, whereas MRS completes up to 16, taking 16.518 s against 271.894 s at 12 players. In GR(1)--GR(1), there is no LTL automaton to construct, but exact optimisation over the recurrence requirements becomes the main cost, and EVE and MRS both complete up to 16 players, at 446.776 s and 449.814 s. This explains why GR(1)--LTL benefits most from MRS: the compact construction keeps the product small, whereas GR(1)--GR(1) has no such blow-up to avoid, but pays for exact optimisation. As the formula grows, with the arena fixed, all six curves complete every size we tested; MRS stays below 0.509 s in LTL--LTL and below 0.485 s in GR(1)--LTL, while EVE rises to 5.491 s and 5.612 s. The gossip family and the complete scaling study are in the supplementary material.

\section{Conclusion}

In this paper, we introduced Minimal Rational Synthesis, the problem of computing a shortest equilibrium witness for a given winner set. Our approach restricts the product to punishing-secure states and transitions, and then computes a shortest accepting lasso in the restricted graph. We characterised the complexity of the problem in the LTL--LTL, GR(1)--LTL and GR(1)--GR(1) settings, and implemented exact procedures for each of them in EVE. Our experiments show that MRS often returns substantially shorter witnesses, at a runtime cost that depends on the language of the goals and of the specification.

Several avenues for future work remain. First, MRS counts lasso edges. Weighted transitions, application-specific costs such as waiting time, and the relationship between lasso length and the total memory of the equilibrium profile, punishment strategies included, could refine this measure. Second, minimality is relative to the constructed product, and comparing a wider range of automata constructions would show how sensitive the optimum is to this choice. Third, MRS takes the winner set as input; minimising across all feasible winner sets is a natural extension. Finally, symbolic or compositional constructions could remove the explicit-arena bottleneck, provided they preserve the Nash-equilibrium characterisation.

\section*{Acknowledgements}
Kokulan acknowledges that this work was supported by the United Kingdom Research and Innovation (grant EP/S023208/1), UKRI Centre for Doctoral Training in Robotics and Autonomous Systems at the University of Edinburgh and Heriot-Watt University.

\bibliography{aaai2027}

@inproceedings{fisman2010rational,
	title = {Rational {Synthesis}},
	author = {Fisman, Dana and Kupferman, Orna and Lustig, Yoad},
	booktitle = {Tools and {Algorithms} for the {Construction} and {Analysis} of {Systems} ({TACAS} 2010)},
	series = {Lecture Notes in Computer Science},
	volume = {6015},
	pages = {190--204},
	publisher = {Springer},
	year = {2010},
	doi = {10.1007/978-3-642-12002-2_16},
}

@article{wooldridge2016rv,
	title = {Rational {Verification}: {From} {Model} {Checking} to {Equilibrium} {Checking}},
	volume = {30},
	copyright = {Copyright (c)},
	issn = {2374-3468},
	shorttitle = {Rational {Verification}},
	url = {https://ojs.aaai.org/index.php/AAAI/article/view/9878},
	doi = {10.1609/aaai.v30i1.9878},
	language = {en},
	number = {1},
	urldate = {2026-04-24},
	journal = {Proceedings of the AAAI Conference on Artificial Intelligence},
	author = {Wooldridge, Michael and Gutierrez, Julian and Harrenstein, Paul and Marchioni, Enrico and Perelli, Giuseppe and Toumi, Alexis},
	month = mar,
	year = {2016},
}

@inproceedings{gutierrez2018eve,
	address = {Cham},
	title = {{EVE}: {A} {Tool} for {Temporal} {Equilibrium} {Analysis}},
	isbn = {978-3-030-01090-4},
	shorttitle = {{EVE}},
	doi = {10.1007/978-3-030-01090-4_35},
	language = {en},
	booktitle = {Automated {Technology} for {Verification} and {Analysis}},
	publisher = {Springer International Publishing},
	author = {Gutierrez, Julian and Najib, Muhammad and Perelli, Giuseppe and Wooldridge, Michael},
	editor = {Lahiri, Shuvendu K. and Wang, Chao},
	year = {2018},
	pages = {551--557},
}

@article{gutierrez2017reasoning,
	title = {Reasoning about equilibria in game-like concurrent systems},
	author = {Gutierrez, Julian and Harrenstein, Paul and Wooldridge, Michael},
	journal = {Annals of Pure and Applied Logic},
	volume = {168},
	number = {2},
	pages = {373--403},
	year = {2017},
	doi = {10.1016/j.apal.2016.10.009},
}

@article{gutierrez2020automated,
	title = {Automated temporal equilibrium analysis: {Verification} and synthesis of multi-player games},
	author = {Gutierrez, Julian and Najib, Muhammad and Perelli, Giuseppe and Wooldridge, Michael},
	journal = {Artificial Intelligence},
	volume = {287},
	pages = {103353},
	year = {2020},
	doi = {10.1016/j.artint.2020.103353},
}

@article{gutierrez2023complexity,
	title = {On the complexity of rational verification},
	volume = {91},
	issn = {1573-7470},
	url = {https://doi.org/10.1007/s10472-022-09804-3},
	doi = {10.1007/s10472-022-09804-3},
	language = {en},
	number = {4},
	urldate = {2026-04-24},
	journal = {Annals of Mathematics and Artificial Intelligence},
	author = {Gutierrez, Julian and Najib, Muhammad and Perelli, Giuseppe and Wooldridge, Michael},
	month = aug,
	year = {2023},
	pages = {409--430},
}

@article{kupferman2022ltl,
	title = {The {Complexity} of {LTL} {Rational} {Synthesis}},
	volume = {25},
	issn = {1529-3785},
	url = {https://dl.acm.org/doi/10.1145/3648473},
	doi = {10.1145/3648473},
	number = {2},
	urldate = {2026-04-24},
	journal = {ACM Trans. Comput. Logic},
	author = {Kupferman, Orna and Shenwald, Noam},
	month = apr,
	year = {2024},
	pages = {10:1--10:31},
}

@inproceedings{piterman2006reactive,
	address = {Berlin, Heidelberg},
	title = {Synthesis of {Reactive}(1) {Designs}},
	isbn = {978-3-540-31622-0},
	doi = {10.1007/11609773_24},
	language = {en},
	booktitle = {Verification, {Model} {Checking}, and {Abstract} {Interpretation}},
	publisher = {Springer},
	author = {Piterman, Nir and Pnueli, Amir and Sa’ar, Yaniv},
	editor = {Emerson, E. Allen and Namjoshi, Kedar S.},
	year = {2006},
	pages = {364--380},
}

@inproceedings{piterman2006rabin,
	title = {Faster {Solutions} of {Rabin} and {Streett} {Games}},
	issn = {1043-6871},
	url = {https://ieeexplore.ieee.org/document/1691238},
	doi = {10.1109/LICS.2006.23},
	urldate = {2026-04-24},
	booktitle = {21st {Annual} {IEEE} {Symposium} on {Logic} in {Computer} {Science} ({LICS}'06)},
	author = {Piterman, N. and Pnueli, A.},
	month = aug,
	year = {2006},
	pages = {275--284},
}

@inproceedings{gastin2001fast,
	address = {Berlin, Heidelberg},
	title = {Fast {LTL} to {Büchi} {Automata} {Translation}},
	isbn = {978-3-540-44585-2},
	doi = {10.1007/3-540-44585-4_6},
	language = {en},
	booktitle = {Computer {Aided} {Verification}},
	publisher = {Springer},
	author = {Gastin, Paul and Oddoux, Denis},
	editor = {Berry, Gérard and Comon, Hubert and Finkel, Alain},
	year = {2001},
	pages = {53--65},
}

@inproceedings{duretlutz2016spot,
	address = {Cham},
	title = {Spot 2.0 — {A} {Framework} for {LTL} and $\omega$-{Automata} {Manipulation}},
	isbn = {978-3-319-46520-3},
	doi = {10.1007/978-3-319-46520-3_8},
	language = {en},
	booktitle = {Automated {Technology} for {Verification} and {Analysis}},
	publisher = {Springer International Publishing},
	author = {Duret-Lutz, Alexandre and Lewkowicz, Alexandre and Fauchille, Amaury and Michaud, Thibaud and Renault, \'Etienne and Xu, Laurent},
	editor = {Artho, Cyrille and Legay, Axel and Peled, Doron},
	year = {2016},
	pages = {122--129},
}

@inproceedings{jankola2024tighter,
	address = {Cham},
	title = {Tighter {Construction} of {Tight} {Büchi} {Automata}},
	isbn = {978-3-031-57228-9},
	doi = {10.1007/978-3-031-57228-9_12},
	language = {en},
	booktitle = {Foundations of {Software} {Science} and {Computation} {Structures}},
	publisher = {Springer Nature Switzerland},
	author = {Jankola, Marek and Strejček, Jan},
	editor = {Kobayashi, Naoki and Worrell, James},
	year = {2024},
	pages = {234--255},
}

@inproceedings{ehlers2010short,
	address = {Berlin, Heidelberg},
	title = {Short {Witnesses} and {Accepting} {Lassos} in $\omega$-{Automata}},
	isbn = {978-3-642-13089-2},
	doi = {10.1007/978-3-642-13089-2_22},
	language = {en},
	booktitle = {Language and {Automata} {Theory} and {Applications}},
	publisher = {Springer},
	author = {Ehlers, Rüdiger},
	editor = {Dediu, Adrian-Horia and Fernau, Henning and Martín-Vide, Carlos},
	year = {2010},
	pages = {261--272},
}

@inproceedings{ehlers2019hard,
	address = {Cham},
	title = {How {Hard} {Is} {Finding} {Shortest} {Counter}-{Example} {Lassos} in {Model} {Checking}?},
	isbn = {978-3-030-30942-8},
	doi = {10.1007/978-3-030-30942-8_16},
	language = {en},
	booktitle = {Formal {Methods} – {The} {Next} 30 {Years}},
	publisher = {Springer International Publishing},
	author = {Ehlers, Rüdiger},
	editor = {ter Beek, Maurice H. and McIver, Annabelle and Oliveira, José N.},
	year = {2019},
	pages = {245--261},
}

@article{nash1950equilibrium,
	title = {Equilibrium points in n-person games},
	volume = {36},
	url = {https://www.pnas.org/doi/10.1073/pnas.36.1.48},
	doi = {10.1073/pnas.36.1.48},
	number = {1},
	urldate = {2026-04-29},
	journal = {Proceedings of the National Academy of Sciences},
	publisher = {Proceedings of the National Academy of Sciences},
	author = {Nash, John F.},
	month = jan,
	year = {1950},
	pages = {48--49},
}

@article{alur2002atl,
	title = {Alternating-time temporal logic},
	volume = {49},
	issn = {0004-5411},
	url = {https://dl.acm.org/doi/10.1145/585265.585270},
	doi = {10.1145/585265.585270},
	number = {5},
	urldate = {2026-04-29},
	journal = {J. ACM},
	author = {Alur, Rajeev and Henzinger, Thomas A. and Kupferman, Orna},
	month = sep,
	year = {2002},
	pages = {672--713},
}

@inproceedings{pnueli1977temporal,
	title = {The temporal logic of programs},
	issn = {0272-5428},
	url = {https://ieeexplore.ieee.org/document/4567924},
	doi = {10.1109/SFCS.1977.32},
	urldate = {2026-04-29},
	booktitle = {18th {Annual} {Symposium} on {Foundations} of {Computer} {Science} (sfcs 1977)},
	author = {Pnueli, Amir},
	month = oct,
	year = {1977},
	pages = {46--57},
}

@InProceedings{vardiWolper1986automata,
    author = 	 {Moshe Y. Vardi and Pierre Wolper},
    title = 	 {An Automata-Theoretic Approach to Automatic Program Verification (Preliminary Report)},
    booktitle =  {Proceedings of the First Annual IEEE Symposium on Logic in Computer Science (LICS 1986)},
    year =	 {1986},
    month =	 {June}, 
    pages =      {332--344 },
    location =   {Cambridge, MA, USA}, 
    publisher =	 {IEEE Computer Society Press}
  }

@inproceedings{piterman2006determinization,
	title = {From {Nondeterministic} {B{\"u}chi} and {Streett} {Automata} to {Deterministic} {Parity} {Automata}},
	issn = {1043-6871},
	url = {https://ieeexplore.ieee.org/document/1691236},
	doi = {10.1109/LICS.2006.28},
	urldate = {2026-04-29},
	booktitle = {21st {Annual} {IEEE} {Symposium} on {Logic} in {Computer} {Science} ({LICS}'06)},
	author = {Piterman, N.},
	month = aug,
	year = {2006},
	pages = {255--264},
}

@article{kupferman2016synthesis,
author = {Kupferman, Orna and Perelli, Giuseppe and Vardi, Moshe Y.},
title = {Synthesis with rational environments},
year = {2016},
issue_date = {Sep 2016},
publisher = {Springer},
address = {USA},
volume = {78},
number = {1},
issn = {1012-2443},
url = {https://doi.org/10.1007/s10472-016-9508-8},
doi = {10.1007/s10472-016-9508-8},
journal = {Annals of Mathematics and Artificial Intelligence},
month = sep,
pages = {3–20},
numpages = {18}
}

@article{alur1999reactiveModules,
	title = {Reactive {Modules}},
	volume = {15},
	issn = {1572-8102},
	url = {https://doi.org/10.1023/A:1008739929481},
	doi = {10.1023/A:1008739929481},
	language = {en},
	number = {1},
	urldate = {2026-06-23},
	journal = {Formal Methods in System Design},
	author = {Alur, Rajeev and Henzinger, Thomas A.},
	month = jul,
	year = {1999},
	pages = {7--48},
}

@inproceedings{condurache2018concurrent,
	title = {The {Complexity} of {Rational} {Synthesis} for {Concurrent} {Games}},
	author = {Condurache, Rodica and Oualhadj, Youssouf and Troquard, Nicolas},
	booktitle = {29th {International} {Conference} on {Concurrency} {Theory} ({CONCUR} 2018)},
	series = {LIPIcs},
	volume = {118},
	pages = {38:1--38:15},
	publisher = {Schloss Dagstuhl -- Leibniz-Zentrum f{\"u}r Informatik},
	year = {2018},
	doi = {10.4230/LIPIcs.CONCUR.2018.38},
}

@inproceedings{brice2023rational,
	title = {Rational {Verification} for {Nash} and {Subgame}-{Perfect} {Equilibria} in {Graph} {Games}},
	author = {Brice, L{\'e}onard and Raskin, Jean-Fran{\c{c}}ois and van den Bogaard, Marie},
	booktitle = {48th {International} {Symposium} on {Mathematical} {Foundations} of {Computer} {Science} ({MFCS} 2023)},
	series = {LIPIcs},
	volume = {272},
	pages = {26:1--26:15},
	publisher = {Schloss Dagstuhl -- Leibniz-Zentrum f{\"u}r Informatik},
	year = {2023},
	doi = {10.4230/LIPIcs.MFCS.2023.26},
}

@inproceedings{bruyere2024noncooperative,
	title = {The {Non}-{Cooperative} {Rational} {Synthesis} {Problem} for {SPEs} and $\omega$-{Regular} {Objectives}},
	author = {Bruy{\`e}re, V{\'e}ronique and Raskin, Jean-Fran{\c{c}}ois and Reynouard, Alexis and van den Bogaard, Marie},
	booktitle = {36th {International} {Conference} on {Concurrency} {Theory} ({CONCUR} 2025)},
	series = {LIPIcs},
	volume = {348},
	pages = {12},
	publisher = {Schloss Dagstuhl -- Leibniz-Zentrum f{\"u}r Informatik},
	year = {2025},
	doi = {10.4230/LIPIcs.CONCUR.2025.12},
}

@inproceedings{kwiatkowska2020multiplayer,
	title = {Multi-player {Equilibria} {Verification} for {Concurrent} {Stochastic} {Games}},
	author = {Kwiatkowska, Marta and Norman, Gethin and Parker, David and Santos, Gabriel},
	booktitle = {Quantitative {Evaluation} of {Systems} ({QEST} 2020)},
	series = {Lecture Notes in Computer Science},
	volume = {12289},
	pages = {74--95},
	publisher = {Springer},
	year = {2020},
}

@inproceedings{pnueliRosner1989synthesis,
	address = {New York, NY, USA},
	series = {{POPL} '89},
	title = {On the synthesis of a reactive module},
	isbn = {978-0-89791-294-5},
	url = {https://dl.acm.org/doi/10.1145/75277.75293},
	doi = {10.1145/75277.75293},
	urldate = {2026-06-23},
	booktitle = {Proceedings of the 16th {ACM} {SIGPLAN}-{SIGACT} symposium on {Principles} of programming languages},
	publisher = {Association for Computing Machinery},
	author = {Pnueli, A. and Rosner, R.},
	month = jan,
	year = {1989},
	pages = {179--190},
}

@incollection{karp1972reducibility,
	address = {Boston, MA},
	title = {Reducibility among {Combinatorial} {Problems}},
	isbn = {978-1-4684-2001-2},
	url = {https://doi.org/10.1007/978-1-4684-2001-2_9},
	doi = {10.1007/978-1-4684-2001-2_9},
	language = {en},
	urldate = {2026-06-23},
	booktitle = {Complexity of {Computer} {Computations}: {Proceedings} of a symposium on the {Complexity} of {Computer} {Computations}, held {March} 20–22, 1972, at the {IBM} {Thomas} {J}. {Watson} {Research} {Center}, {Yorktown} {Heights}, {New} {York}, and sponsored by the {Office} of {Naval} {Research}, {Mathematics} {Program}, {IBM} {World} {Trade} {Corporation}, and the {IBM} {Research} {Mathematical} {Sciences} {Department}},
	publisher = {Springer US},
	author = {Karp, Richard M.},
	editor = {Miller, Raymond E. and Thatcher, James W. and Bohlinger, Jean D.},
	year = {1972},
	pages = {85--103},
}

@inproceedings{ignatiev2018pysat,
	address = {Cham},
	title = {{PySAT}: {A} {Python} {Toolkit} for {Prototyping} with {SAT} {Oracles}},
	isbn = {978-3-319-94144-8},
	shorttitle = {{PySAT}},
	doi = {10.1007/978-3-319-94144-8_26},
	language = {en},
	booktitle = {Theory and {Applications} of {Satisfiability} {Testing} – {SAT} 2018},
	publisher = {Springer International Publishing},
	author = {Ignatiev, Alexey and Morgado, Antonio and Marques-Silva, Joao},
	editor = {Beyersdorff, Olaf and Wintersteiger, Christoph M.},
	year = {2018},
	pages = {428--437},
}

@inproceedings{pgsolver,
	title = {Solving {Parity} {Games} in {Practice}},
	author = {Friedmann, Oliver and Lange, Martin},
	booktitle = {Automated {Technology} for {Verification} and {Analysis} ({ATVA} 2009)},
	series = {Lecture Notes in Computer Science},
	volume = {5799},
	pages = {182--196},
	publisher = {Springer},
	year = {2009},
	doi = {10.1007/978-3-642-04761-9_15},
}

@article{krentel1988optimization,
  title={The complexity of optimization problems},
  author={Krentel, Mark W.},
  journal={Journal of Computer and System Sciences},
  volume={36},
  number={3},
  pages={490--509},
  year={1988},
  publisher={Elsevier}
}

@article{wagner1990bounded,
  title={Bounded query classes},
  author={Wagner, Klaus W.},
  journal={SIAM Journal on Computing},
  volume={19},
  number={5},
  pages={833--846},
  year={1990},
  publisher={SIAM}
}

\clearpage
\appendix
\section{Supplementary Material}
\subsection{Supplementary Overview}

This supplementary material contains the deferred proofs, the full client--server arena underlying Example~\ref{ex:client-server}, the implementation architecture and setting-specific procedures, the experimental protocol and benchmark semantics, and the complete CRS results needed to interpret the main results and the evaluation tables.

\subsection{Deferred Proofs}

\begin{proposition}[Exponential shortest witnesses]
\label{prop:exp-witness}
There are GR(1)--LTL MRS instances with a fixed constant-size explicit arena and an LTL specification $\varphi_n$ of size polynomial in $n$ whose shortest witness has length exponential in $n$.
\end{proposition}

\begin{proof}
Fix two atomic propositions: a data bit $b$ and a delimiter $\#$. Take the constant-size arena with three states, labelled $\{\#\}$, $\{b\}$ and $\emptyset$, in which a single player moves freely between them, so that its outcomes are exactly the infinite words over this three-letter alphabet. Let all player goals be tautological GR(1) objectives and take $W=N$, so the equilibrium and punishment components are vacuous and every outcome satisfying the specification is a witness.

The specification $\varphi_n$ enforces a delimiter every $n+1$ positions: the initial position carries $\#$, and every $\#$-position is followed by exactly $n$ non-delimiter positions and then another $\#$, which is expressed by
\[
\mathbf{G}\Bigl(\#\rightarrow\mathbf{X}^{n+1}\#\wedge\textstyle\bigwedge_{1\le j\le n}\neg\mathbf{X}^{j}\#\Bigr).
\]
The $n$ values of $b$ between consecutive delimiters encode one counter value, most significant bit first. In addition, $\varphi_n$ requires the first block to encode $0^n$, every subsequent block to be the binary successor of the previous block, and the all-ones block to repeat forever once it is reached. Because the block length is fixed, the correspondence between positions of consecutive blocks and the carry propagation are expressed with the bounded next-operators $\mathbf{X}^{j}$ for $j\le n+1$; hence $|\varphi_n|$ is polynomial in $n$.

The counter starts at $0^n$ and is incremented at every block boundary until it reaches $1^n$, so a satisfying trace passes through all $2^n$ counter values before the terminal block may repeat; the loop of the lasso is that terminal block. Every satisfying lasso therefore has prefix length $2^{\Omega(n)}$, while the arena stays constant-size and the specification stays polynomial. Any procedure that prints such a witness takes exponential time.
\end{proof}

\paragraph{Full proof of Theorem~\ref{thm:correctness} (Correctness and minimality).}
We first realise any accepting lasso as a finite-memory Nash equilibrium, mirroring the right-to-left direction of the EVE characterisation \cite{gutierrez2020automated}. Fix $W\subseteq N$ and let $\eta=\mu\nu^\omega\in\mathcal{L}(\widehat{H}_W)$, with projection $\pi^\star=\mathrm{proj}(\eta)$. The profile $\vec\sigma$ replays $\eta$: as long as nobody has deviated, each player plays its component of the action profile labelling the current edge, which traces out $\pi^\star$. Since $\eta$ is accepted, the winners in $W$ all meet their objectives along $\pi^\star$, while the losers $L_W=N\setminus W$ do not. When the specification-acceptance component is nondeterministic, $\eta$ fixes one accepting run of the specification automaton; punishment depends only on the deterministic punishment projection $\rho$, so the replay is well defined regardless of that choice.

It remains to discourage deviations, and a Nash equilibrium only has to withstand one player deviating at a time. A winner already has payoff $1$, so it has nothing to gain and we need not react. Suppose instead that a loser $\ell$ deviates at some product state $q$ on the lasso. Along any unilateral deviation considered in the Nash condition, the first mismatch with the prescribed action profile identifies the deviating player $\ell$, which each player's memory detects because it reads the action profile. Because $\eta$ survived the restriction, $\rho(q)$ lies in $\mathrm{Pun}_\ell$ and the edge is punishing-secure for $\ell$, so every enabled reply of $\ell$ leads to a successor $q'$ with $\rho(q')\in \mathrm{Pun}_\ell$. From there the other players abandon the lasso and follow a punishment strategy witnessing $\rho(q')\in \mathrm{Pun}_\ell$, which ensures that every continuation consistent with it violates $\gamma_\ell$. The profile stores its position along $\eta$ and, after a deviation, the finite memory of the selected punishment strategy, including the relevant monitor state; hence it is finite-memory. No deviation helps anyone, so $\vec\sigma$ is a Nash equilibrium, its outcome is $\pi^\star$, and its winners are exactly $W$.

Conversely, let $\eta$ be an accepted ultimately periodic run of $H_W$ whose projection is the outcome of a Nash equilibrium whose winners are exactly $W$. Every loser $\ell\in L_W$ must remain punishable after each on-lasso unilateral alternative. Suppose not, so that after some on-lasso history and some unilateral alternative of $\ell$ the resulting punishment-product state lies outside $\mathrm{Pun}_\ell$. Then, against the continuation strategies that the equilibrium prescribes for the coalition $N\setminus\{\ell\}$, there is a response of $\ell$ whose induced play satisfies $\gamma_\ell$. Player $\ell$ could therefore follow the equilibrium up to that history and then switch to this response, raising its payoff from $0$ to $1$ and contradicting the Nash condition. Hence every state of $\eta$ has its punishment component in $\bigcap_{\ell\in L_W}\mathrm{Pun}_\ell$ and every edge of $\eta$ lies in $\bigcap_{\ell\in L_W}\mathit{Sec}_\ell$, so all of its states and transitions survive the restriction from $H_W$ to $\widehat{H}_W$ and $\eta\in\mathcal{L}(\widehat{H}_W)$. Thus the accepting lassos of $\widehat{H}_W$ are exactly the accepting product lassos with winner set $W$ that an equilibrium can sustain.

Finally, $\widehat{H}_W$ is finite, so a shortest accepting lasso exists whenever $\mathcal{L}(\widehat{H}_W)\neq\emptyset$. The lasso-search step is exact, so the returned $\eta^\star$ has minimum length among all elements of $\mathcal{L}(\widehat{H}_W)$, and the algorithm reports no witness precisely when $\mathcal{L}(\widehat{H}_W)=\emptyset$. Minimality is therefore relative to the product $\widehat{H}_W$ actually constructed (Remark~\ref{rem:product-relative}). Together with the realisation above, this proves Theorem~\ref{thm:correctness}.

\paragraph{Full proof of Theorem~\ref{thm:complexity-ltl-ltl} (Complexity of LTL--LTL MRS).}
\emph{Membership.} For the input winner set $W$, combine the objective and payoff-vector conditions into the single LTL formula
\[
  \theta_W=\varphi\wedge\bigwedge_{i\in W}\gamma_i\wedge\bigwedge_{\ell\notin W}\neg\gamma_\ell.
\]
Translate $\theta_W$ into a nondeterministic B\"uchi automaton $A_{\theta_W}$, of singly exponential size \cite{vardiWolper1986automata}. Since this automaton is used only to recognise the proposed outcome, nondeterminism is existential and does not affect the punishment construction. Punishment is computed with respect to each loser's own objective, exactly as in EVE \cite{gutierrez2020automated,gutierrez2023complexity}: for each $\ell\notin W$ we translate $\gamma_\ell$ into a deterministic parity automaton $A_{\gamma_\ell}$, at most doubly exponential, and solve the sequentialised two-player parity game in which the coalition $N\setminus\{\ell\}$ forces violation of $\gamma_\ell$. The product
\[
  H_W = A \times A_{\theta_W} \times \prod_{\ell\notin W} A_{\gamma_\ell}
\]
of the arena with the acceptance automaton and the losers' punishment automata therefore has doubly exponential size, since the number and size of the objective formulas are part of the input. The punishment region $\mathrm{Pun}_\ell$ of each loser is computed by a parity game on that loser's own product $A\times A_{\gamma_\ell}$ and then lifted to $H_W$; the punishing-secure-edge restriction---keeping states whose punishment component lies in every $\mathrm{Pun}_\ell$ and edges whose unilateral $\ell$-variants stay there---is polynomial in $|H_W|$, so $\widehat{H}_W$ is built within doubly exponential time. The lasso acceptance is a single B\"uchi condition: the specification and payoff-vector requirements are conjoined at the LTL level into $\theta_W$ and translated once into $A_{\theta_W}$, while the loser automata $A_{\gamma_\ell}$ only compute punishment regions and remove unsafe transitions, adding no acceptance dimensions. Thus, since a shortest accepting lasso for a single B\"uchi condition is computable in polynomial time \cite{ehlers2010short}, a shortest accepting lasso of $\widehat{H}_W$ is found in time polynomial in $|\widehat{H}_W|$, i.e.\ within doubly exponential time, so for the input winner set $W$ both \textsc{MRS-D} and \textsc{MRS-Out} are solvable in $2\textsc{EXPTIME}$; and since $\widehat{H}_W$ carries a single B\"uchi condition a shortest accepting lasso has size linear in the explicit graph, up to the prefix-plus-loop encoding, and is output within that bound.

\emph{Hardness.} \textsc{MRS-Out} is $2\textsc{EXPTIME}$-hard, and the hardness comes from punishment: with $W=N$ and no losers a witness is a single path whose trace satisfies $\varphi$, which is only existential LTL model checking, whereas keeping one loser punishable is a two-player LTL game. Reduce from LTL realisability, which is $2\textsc{EXPTIME}$-complete \cite{pnueliRosner1989synthesis}. Given a formula $\psi$ over input and output signals, build an arena in which one distinguished player $\ell$ controls the inputs and the remaining players jointly control the outputs, and set $\gamma_\ell=\neg\psi$; then the coalition $N\setminus\{\ell\}$ can force $\neg\gamma_\ell$, i.e.\ can punish $\ell$, from the initial state exactly when the output players realise $\psi$. Fix $W=N\setminus\{\ell\}$ with trivially satisfiable winner goals and a specification $\varphi$ that holds along the intended outcome. A punishing-secure lasso with winner set $W$ then exists iff $\psi$ is realisable. Since \textsc{MRS-Out} must in particular decide whether any witness exists, it is $2\textsc{EXPTIME}$-hard, and with the membership above it is $2\textsc{EXPTIME}$-complete. The lower bound does not transfer to the \emph{bounded} problem \textsc{MRS-D}: a shortest witness can be doubly exponentially long, so a bound $k$ capturing mere existence is exponentially long in binary, and no polynomially encoded $k$ reduces existence to \textsc{MRS-D}. \textsc{MRS-D} is nonetheless in $2\textsc{EXPTIME}$, since in the single-B\"uchi case the optimum has a linear explicit-graph bound and can be computed and compared against $k$ within doubly exponential time.

\paragraph{Full proof of Theorem~\ref{thm:complexity-gr1-ltl} (Complexity of GR(1)--LTL MRS).}
\emph{Membership.} The LTL specification is the only source of exponential automata behaviour: the GR(1) goals use polynomial-size direct monitors and polynomial-time punishment games, and the specification is handled on the fly, so no deterministic parity product is built for it. We use an on-the-fly procedure analogous to explicit-state LTL model checking. The player goals are GR(1) and are tracked by deterministic recurrence monitors of polynomial size, while the LTL specification $\varphi$ is handled implicitly by a tableau / nondeterministic-B\"uchi construction whose states are subsets of the closure of $\varphi$; determinisation is unnecessary, since the specification is an existential condition on the outcome. For a winner set $W$, a nondeterministic procedure guesses a lasso one transition at a time and stores only the current arena state, the GR(1) monitor states, the current tableau state, the guessed loop-entry product state, a binary counter bounding the total length by $k$, and the loop-acceptance progress bits. Punishing and punishing-secure-edge tests use the losers' GR(1) punishment games, which are one-pair Streett/Rabin games on the direct arena--monitor product, solvable in polynomial time \cite{gutierrez2023complexity}, and are independent of the specification automaton; since punishment for $\ell$ depends only on the arena state and the GR(1) monitor state for $\gamma_\ell$, the region $\mathrm{Pun}_\ell$ lifts uniformly over the specification-automaton component of $Q_W$. All stored information is of polynomial size, so the procedure runs in nondeterministic polynomial space; by Savitch's theorem, \textsc{MRS-D} is in $\textsc{PSPACE}$.

\emph{Hardness.} Taking all player goals tautological and fixing $W=N$ makes the punishment component vacuous, so the problem contains existential LTL model checking on a finite transition system, which is $\textsc{PSPACE}$-hard. For a model-checking instance over an arena with state set $S$, let $B_\varphi$ be the nondeterministic B\"uchi automaton produced by the fixed tableau construction for $\varphi$ \cite{vardiWolper1986automata}, and set
\[
k=2\,|S|\cdot|B_\varphi| .
\]
If the product of the arena with $B_\varphi$ has an accepting run, then it has an accepting lasso within this bound, whose prefix and loop each traverse at most $|S|\cdot|B_\varphi|$ edges. Since $B_\varphi$ is effectively constructible and singly exponential in $|\varphi|$, the binary encoding of $k$ has length polynomial in the input, and the bounded MRS question is then equivalent to the existence question. This matches the $\textsc{PSPACE}$-complete GR(1)--LTL rational verification problem \cite{gutierrez2023complexity}. Hence \textsc{MRS-D} is $\textsc{PSPACE}$-complete.

\emph{Search.} Finding the optimum length by searching over the at most exponential length range, and reconstructing a witness by self-reduction, uses polynomial space but may take exponential time. A shortest witness can itself be exponentially long: a polynomial-size LTL specification can force a witness of length $2^n$ on a fixed constant-size arena (Proposition~\ref{prop:exp-witness}). The exponential-time upper bound is thus unavoidable in general, since the output witness itself may have exponential length.

\paragraph{Full proof of Theorem~\ref{thm:complexity-gr1-gr1} (Complexity of GR(1)--GR(1) MRS).}
\emph{\textsc{MRS-D} membership.} In the fully direct construction neither the goals nor the specification are determinised: all GR(1) objectives use recurrence monitors, and the restricted graph $\widehat{H}_W$ is polynomial in the explicit arena and monitor sizes. Each player's GR(1) satisfaction is a property of the loop's infinitely-often set and is checked directly on the loop, so the search graph does not interleave a separate monitor per player and stays polynomial in the number of players; the per-loser recurrence monitors enter only the individual punishment games, which are solved one loser at a time. Once it is fixed which disjunct of each GR(1) formula holds, with $r$ recurrence requirements over an $n$-state graph, any accepting lasso has an accepted variant with a simple prefix of length at most $n-1$ and a loop of length $O(rn)$: the loop is rebuilt as $r$ connecting segments, each a shortest path of at most $n$ edges, visiting a single representative for each required recurrence set, and the prefix is short-cut to a simple path. This gives the polynomial certificate required for \textsc{NP} membership. A certificate is therefore a lasso of polynomial length together with the relevant acceptance choices; verifying the path, the loop closure, the induced infinitely-often set, the exact winner set, and the polynomial-time punishing and punishing-secure-edge conditions is polynomial. Hence \textsc{MRS-D} is in $\textsc{NP}$.

\emph{\textsc{MRS-D} hardness.} Reduce Minimum Set Cover \cite{karp1972reducibility}. Let the Set Cover instance be $(U,\mathcal{S})$, where $U=\{e_1,\ldots,e_m\}$ and $\mathcal{S}=\{S_1,\ldots,S_n\}$. Build a game with initial state $r$ and one state $s_j$ for each set $S_j$. A selector player chooses the next set state, so there are transitions from $r$ to every $s_j$ and transitions $s_j\to s_k$ for all $j,k$, including $j=k$. Label $s_j$ with proposition $p_i$ exactly when $e_i\in S_j$, and label $r$ with the empty set. For each element $e_i$, add a player whose GR(1) goal is $\mathbf{G}\mathbf{F}\,p_i$, written $\mathbf{G}\mathbf{F}\,\mathit{true}\rightarrow\mathbf{G}\mathbf{F}\,p_i$. The selector has a tautological GR(1) goal, and the GR(1) specification is tautological. Fix the winner set to contain all players, so there are no losers and the punishment restriction is vacuous. An accepting lasso must have, for every $i$, some loop vertex labelled $p_i$, so its loop vertices cover $U$; conversely, a cover $\{S_{j_1},\ldots,S_{j_k}\}$ yields a lasso with one entry edge from $r$ and $k$ cycle edges, of length $k+1$. Hence the shortest accepting lasso has length exactly the minimum cover size plus one, and deciding whether a lasso of length at most $k$ exists decides whether a cover of size at most $k-1$ exists. Thus \textsc{MRS-D} is $\textsc{NP}$-hard.

\emph{\textsc{MRS-Val}.} The optimum length is at most $O(rn)$, hence polynomially bounded, so binary search using $O(\log(rn))$ calls to the $\textsc{NP}$ decision procedure computes it: \textsc{MRS-Val} is in \FPNPlog{}. The same reduction makes the optimum length one more than the minimum set-cover size, a polynomially bounded objective that is \FPNPlog{}-hard \cite{krentel1988optimization,wagner1990bounded}. Hence \textsc{MRS-Val} is \FPNPlog{}-complete.

\emph{\textsc{MRS-Out}.} After the optimum length is known, an optimal lasso is reconstructed by self-reduction using polynomially many further $\textsc{NP}$ specifications, so \textsc{MRS-Out} is in \FPNP{}. Any shortest witness reveals its length and hence solves \textsc{MRS-Val}, so \textsc{MRS-Out} is \FPNPlog{}-hard.

\subsection{Full Client--Server Arena}

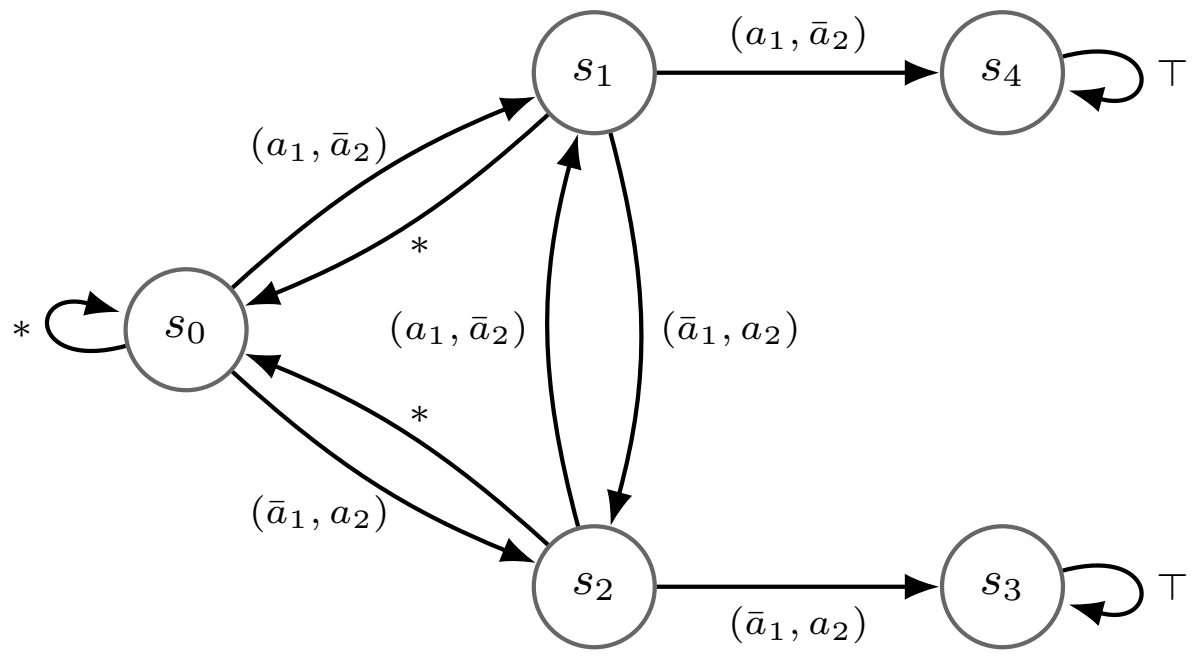
\begin{figure}[t]
\centering
\begin{tikzpicture}[
  >=Latex,
  mystate/.style={circle, draw=black!60, thick, minimum size=8mm, inner sep=1pt, font=\small},
  lab/.style={font=\scriptsize}
]
\node[mystate] (s0) at (0,0) {$s_0$};
\node[mystate] (s1) at (2.7,1.7) {$s_1$};
\node[mystate] (s2) at (2.7,-1.7) {$s_2$};
\node[mystate] (s4) at (5.4,1.7) {$s_4$};
\node[mystate] (s3) at (5.4,-1.7) {$s_3$};

\path[->, thick]
  (s0) edge[loop left]  node[lab]{$\ast$} (s0)
  (s0) edge[bend left=10]  node[lab,above=0.2,pos=.3]{$(a_1,\bar a_2)$} (s1)
  (s1) edge[bend left=10]  node[lab,below,pos=.45]{$\ast$} (s0)
  (s0) edge[bend right=10] node[lab,below=0.2,pos=.3]{$(\bar a_1,a_2)$} (s2)
  (s2) edge[bend right=10] node[lab,above,pos=.45]{$\ast$} (s0)
  (s1) edge[bend left=15]  node[lab,right]{$(\bar a_1,a_2)$} (s2)
  (s2) edge[bend left=15]  node[lab,left]{$(a_1,\bar a_2)$} (s1)
  (s1) edge node[lab,above]{$(a_1,\bar a_2)$} (s4)
  (s2) edge node[lab,below]{$(\bar a_1,a_2)$} (s3)
  (s4) edge[loop right] node[lab]{$\top$} (s4)
  (s3) edge[loop right] node[lab]{$\top$} (s3);
\end{tikzpicture}
\caption{Full two-client client--server arena underlying Example~\ref{ex:client-server}; every edge carries its action profile ($a_i$/$\bar a_i$ is client $i$ requesting/not). $s_0$ is idle, $s_1$/$s_2$ mark client~1/client~2 served, and $s_3$/$s_4$ are the absorbing indefinite-service states for client~1/client~2, reached when the other client requests twice consecutively. $\ast$ marks the both- or neither-request actions $(a_1,a_2),(\bar a_1,\bar a_2)$, all leading to the idle state $s_0$; $\top$ denotes any action profile.}
\label{fig:client-server-full}
\end{figure}

Figure~\ref{fig:client-server-full} gives the complete two-client arena underlying Example~\ref{ex:client-server}; the main-text figure shows only the fragment the example exercises. Each state has one outgoing transition per action profile, for the $5/20$ arena in Table~\ref{tab:mrs-eval}.

\subsection{Implementation Architecture and Procedures}

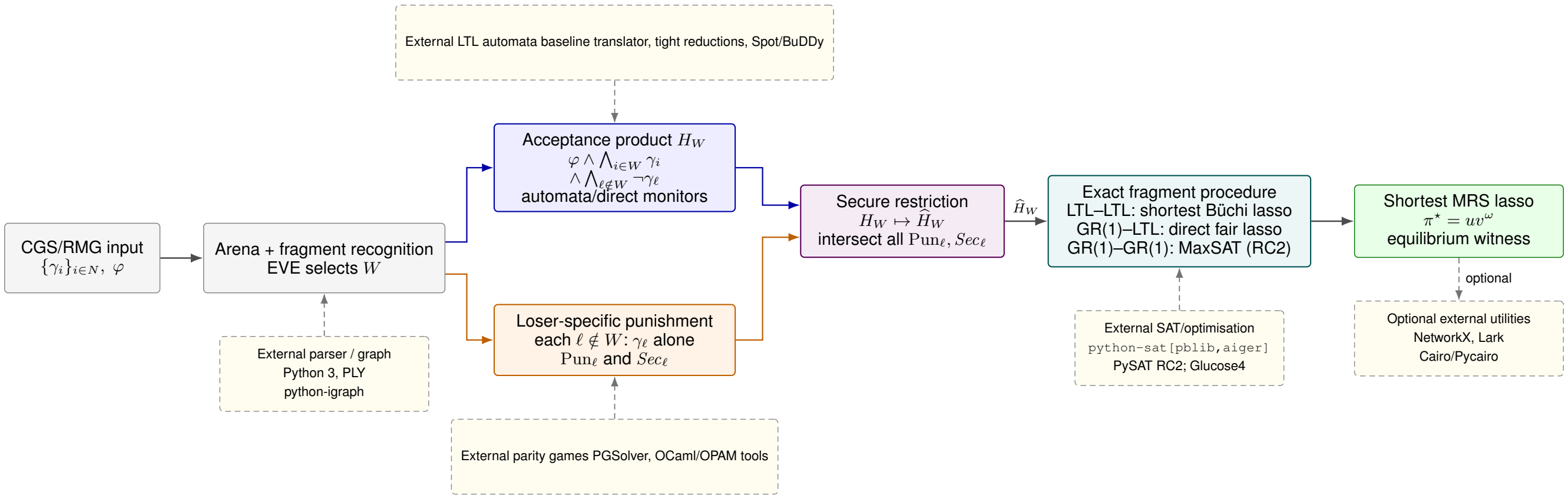
\begin{figure*}[ht]
\centering
\resizebox{.985\textwidth}{!}{%
\begin{tikzpicture}[
  font=\sffamily\small,
  >=Latex,
  node distance=8mm,
  stage/.style={
    draw=black!50,
    line width=.45pt,
    rounded corners=2pt,
    fill=black!4,
    align=center,
    inner xsep=6pt,
    inner ysep=5pt,
    minimum width=29mm,
    minimum height=13mm
  },
  accept/.style={
    stage,
    draw=blue!65!black,
    fill=blue!7,
    line width=.65pt,
    minimum width=45mm
  },
  punish/.style={
    stage,
    draw=orange!75!black,
    fill=orange!10,
    line width=.65pt,
    minimum width=45mm
  },
  mrs/.style={
    stage,
    draw=violet!70!black,
    fill=violet!8,
    line width=.65pt
  },
  output/.style={
    stage,
    draw=green!45!black,
    fill=green!9
  },
  procedure/.style={
    stage,
    draw=teal!65!black,
    fill=teal!7,
    line width=.65pt,
    minimum width=49mm
  },
  dep/.style={
    draw=black!45,
    densely dashed,
    line width=.45pt,
    rounded corners=2pt,
    fill=yellow!7,
    align=center,
    font=\sffamily\scriptsize,
    inner xsep=5pt,
    inner ysep=4pt,
    minimum width=39mm,
    minimum height=14mm
  },
  flow/.style={->,line width=.8pt,draw=black!70},
  acceptflow/.style={->,line width=.7pt,draw=blue!65!black},
  punishflow/.style={->,line width=.7pt,draw=orange!75!black},
  depflow/.style={->,densely dashed,line width=.55pt,draw=black!55}
]
\node[stage] (model) {CGS/RMG input\\$\{\gamma_i\}_{i\in N},\ \varphi$};
\node[stage, right=of model, minimum width=35mm] (front)
  {Arena + fragment recognition\\EVE selects $W$};

\node[accept, above right=2mm and 9mm of front] (acceptance)
  {Acceptance product $H_W$\\
   $\varphi\wedge\bigwedge_{i\in W}\gamma_i$\\[-1pt]
   $\wedge\bigwedge_{\ell\notin W}\neg\gamma_\ell$\\
   automata/direct monitors};
\node[punish, below right=2mm and 9mm of front] (punishment)
  {Loser-specific punishment\\
   each $\ell\notin W$: $\gamma_\ell$ alone\\
   $\mathrm{Pun}_\ell$ and $\mathit{Sec}_\ell$};

\node[mrs, right=12mm of acceptance, yshift=-10mm, minimum width=38mm] (restrict)
  {Secure restriction\\
   $H_W\mapsto\widehat H_W$\\
   intersect all $\mathrm{Pun}_\ell,\mathit{Sec}_\ell$};
\node[procedure, right=of restrict] (search)
  {Exact fragment procedure\\
   LTL--LTL: shortest B\"uchi lasso\\
   GR(1)--LTL: direct fair lasso\\
   GR(1)--GR(1): MaxSAT (RC2)};
\node[output, right=of search, minimum width=39mm] (witness)
  {Shortest MRS lasso\\
   $\pi^\star=uv^\omega$\\
   equilibrium witness};

\node[dep, below=8mm of front] (frontdep)
  {External parser / graph\\
   Python 3, PLY\\
   python-igraph};
\node[dep, above=8mm of acceptance] (autdep)
  {External LTL automata
   baseline translator,
   tight reductions, Spot/BuDDy};
\node[dep, below=8mm of punishment] (pundep)
  {External parity games
   PGSolver,
   OCaml/OPAM tools};
\node[dep, below=8mm of search] (optdep)
  {External SAT/optimisation\\
   \texttt{python-sat[pblib,aiger]}\\
   PySAT RC2; Glucose4};
\node[dep, below=8mm of witness] (auxdep)
  {Optional external utilities\\
   NetworkX, Lark\\
   Cairo/Pycairo};

\draw[flow] (model) -- (front);
\draw[acceptflow] ([yshift=3mm]front.east) -- ++(4mm,0) |- (acceptance.west);
\draw[punishflow] ([yshift=-3mm]front.east) -- ++(4mm,0) |- (punishment.west);
\draw[acceptflow] (acceptance.east) -- ++(5mm,0) |- ([yshift=3mm]restrict.west);
\draw[punishflow] (punishment.east) -- ++(5mm,0) |- ([yshift=-3mm]restrict.west);
\draw[flow] (restrict) -- node[above,font=\sffamily\scriptsize] {$\widehat H_W$} (search);
\draw[flow] (search) -- (witness);
\draw[depflow] (frontdep.north) -- (front.south);
\draw[depflow] (autdep.south) -- (acceptance.north);
\draw[depflow] (pundep.north) -- (punishment.south);
\draw[depflow] (optdep.north) -- (search.south);
\draw[depflow] (witness.south) -- node[right,font=\sffamily\scriptsize] {optional} (auxdep.north);
\end{tikzpicture}%
}
\caption{High-level MRS architecture and external tool dependencies (dashed boxes). For the selected winner set, the combined payoff/specification is used only for witness acceptance, whereas punishment is computed separately from each loser's own objective and lifted into the acceptance product. The procedure box gives the exact search used for each specification fragment; for a CRS specification, EVE selects the winner set $W$ and MRS returns a shortest witness with winner set $W$. Optional explanation and visualisation utilities are outside the timed MRS path.}
\label{fig:mrs-architecture}
\end{figure*}

Figure~\ref{fig:mrs-architecture} summarises the construction and its external tool dependencies.

In Figure~\ref{fig:mrs-architecture}, ``shortest B\"uchi lasso'' is SCC-filtered forward/reverse breadth-first search for a loop visiting the B\"uchi set. ``Direct fair lasso'' enumerates which disjunct of each GR(1) formula holds, and searches pairs of a state and the set of recurrence requirements already met, subject to the states to be visited infinitely often or eventually avoided. ``MaxSAT (RC2)'' sweeps total length upward; RC2 selects the loop split subject to transition, closure, and acceptance clauses.

The dashed boxes name external dependencies. PLY and python-igraph provide parsing and explicit graph storage. The LTL route uses the bundled LTL-to-B\"uchi translator, tight automata reductions, and Spot/BuDDy compact automata. PGSolver handles LTL parity punishment; the direct GR(1) Streett/Rabin solver is implemented on the same graph representation. PySAT RC2 is the GR(1)--GR(1) MaxSAT procedure, with Glucose4 used for SAT validation. NetworkX, Lark, and Cairo/Pycairo support optional explanation or visualisation and are outside the timed MRS path.

\paragraph{Product construction.}
For LTL objectives and specifications, the implementation uses EVE's automata-theoretic construction, with optional compact automata from Spot and tight B\"uchi reductions \cite{vardiWolper1986automata,piterman2006determinization,gastin2001fast,duretlutz2016spot,jankola2024tighter}. Compact construction is applied before lasso optimisation and can change the searched product while preserving the temporal language. Acceptance enforces the exact payoff vector and specification: the goals of players in $W$, the negated goals of players outside $W$, and $\varphi$.

\paragraph{Direct GR(1).}
When the players' goals are recognised as GR(1), the implementation uses a direct GR(1) construction instead of translating each goal to a deterministic parity automaton. A goal is parsed in the recurrence form of the preliminaries,
\[
\bigwedge_i \mathbf{G}\mathbf{F}\,\alpha_i
\;\rightarrow\;
\bigwedge_j \mathbf{G}\mathbf{F}\,\beta_j ,
\]
with $\alpha_i$ and $\beta_j$ propositional. Each implication is monitored by deterministic progress counters for assumptions and guarantees, so satisfaction and violation are represented, under standard GR(1) semantics, by direct Streett/Rabin-style conditions that are also used in the punishment games. This is applied to the player objectives in GR(1)--LTL and to both objectives and the specification in GR(1)--GR(1), avoiding LTL determinisation in each case.

\paragraph{Punishment regions and punishing-secure edges.}
The implementation computes the punishment regions $\mathrm{Pun}_\ell$ and punishing-secure transitions before optimisation, exactly as in the construction above: in LTL via EVE's parity-game machinery, and in direct GR(1) by solving, for each loser's one-pair Streett objective, the dual one-pair Rabin game using attractors, player-closed subgames, and B\"uchi regions \cite{piterman2006rabin,gutierrez2023complexity}.

\paragraph{Setting-specific lasso procedures.}
The final optimisation step uses a different exact procedure per fragment, matching the complexity analysis: acceptance is always evaluated against the combined specification, while punishment is always computed against each deviating loser's own objective.

\emph{LTL--LTL.}
The proof of Theorem~\ref{thm:complexity-ltl-ltl} translates the combined specification and payoff-vector formula $\theta_W=\varphi\wedge\bigwedge_{i\in W}\gamma_i\wedge\bigwedge_{\ell\notin W}\neg\gamma_\ell$ into a nondeterministic B\"uchi automaton, since witness acceptance is existential; the implementation does the same, optionally using a tight or Spot-reduced automaton, and synchronises it with the punishing-secure product. Punishment has already been computed separately against each loser's own objective. The implementation converts the LTL monitor to an ordinary state-based B\"uchi automaton before the graph search: the Spot/tight branch postprocesses the automaton to BA/SBAcc form, and the ltl2ba branch already exposes a single accepting-state predicate. The resulting acceptance graph therefore carries one B\"uchi condition, so a shortest accepting lasso is found by direct breadth-first graph search \cite{ehlers2010short}; no MaxSAT encoding is needed. Minimality is relative to this constructed product (Remark~\ref{rem:product-relative}).

\emph{GR(1)--LTL.}
The LTL specification $\varphi$ is translated into a B\"uchi automaton and is never determinised, while the players' goals keep their direct GR(1) monitors; the punishment regions are computed from the direct GR(1) games and lift uniformly over the specification component. For each winner set, the search enumerates which disjunct of each GR(1) formula holds: a winner is satisfied on a loop either vacuously, by avoiding one assumption, or by visiting all guarantees, and a loser is violated by visiting all assumptions while avoiding one guarantee. Each choice determines the states to be visited infinitely often and those to be eventually avoided, the specification automaton contributes its acceptance sets as recurrence requirements, and a shortest fair lasso is computed by breadth-first search over the graph augmented with a bitmask recording the recurrence requirements already met. This explicit procedure matches the exponential witness-output bound of Theorem~\ref{thm:complexity-gr1-ltl}; the polynomial-space bound itself is obtained by the on-the-fly variant, which we do not implement.

\emph{GR(1)--GR(1).}
Here the fixed-graph shortest-lasso objective is itself $\textsc{NP}$-hard (Theorem~\ref{thm:complexity-gr1-gr1}), so the implementation uses MaxSAT. It sweeps total lasso length in increasing order: at each length, hard clauses encode positions, transitions, loop closure, and acceptance, while soft clauses select the loop structure, so the first feasible exact solution is shortest, with Streett and Rabin requirements encoded as parity dimensions. Direct GR(1) runs may use an existing accepting lasso as an initial upper bound on $B$; completeness follows from the polynomial small-lasso bound of Theorem~\ref{thm:complexity-gr1-gr1}, which caps the optimum at a simple prefix of at most $n_W-1$ edges plus a loop of $O(rn_W)$ edges.

MaxSAT remains available for validation across all fragments, alongside SAT and enumerative baselines; for richer fairness-style acceptance representations the fixed-graph shortest-lasso problem is $\textsc{NP}$-hard in general \cite{ehlers2010short,ehlers2019hard}. In MRS, including direct GR(1) CRS, the tool uses EVE's existing winner-set enumeration to select $W$, then performs exact lasso minimisation within $\widehat{H}_W$. The compact baseline uses the same selected $W$ and the same compact construction as MRS, optimising exactly within that restricted graph. The standard-product exact enumerator is retained as a comparison with the standard product. The tool can also emit certificates containing lasso actions and punishment data.

\subsection{Implementation and Reproduction}

\paragraph{Artefact contents.}
The artefact consists of the MRS extension to EVE, the benchmark models, and two archived measurement exports: a per-run result file covering the 70 displayed test experiments, and a separate export for the scaling rerun of Figure~\ref{fig:evaluation-scaling}. Every reported value comes from the per-run file, and Table~\ref{tab:mrs-eval} shows 12 of its rows; the three tables at the end of this supplement list all 70 experiments. Each row of the per-run file records the input model, the selected winner set, the construction mode, the search procedure, timeout status, the arena, product, restricted-graph and witness-graph sizes, the lasso length, and the ten per-run timings behind each reported median. The benchmark models are grouped into the fixed-benchmark set and the four generated scaling suites named under Figure~\ref{fig:evaluation-scaling}. Code and data are available at the repository linked on the first page, and the procedure below describes how to reproduce every reported value.

\paragraph{Software stack.}
The 70-case comparison was run with Python 3.14 on a MacBook Pro M3 Max with 64GB RAM and a 10 minute timeout per run; each displayed runtime is the median of ten runs. The separate CRS/MRS scaling study in Figure~\ref{fig:evaluation-scaling} uses the plotted 30 minute cutoff. The implementation uses python-igraph for explicit graphs, Spot/BuDDy and tight automata reductions for compact LTL products, PGSolver for LTL parity punishment games, and PySAT/RC2 for the GR(1)--GR(1) optimisation procedure. All reported values come from the checked-in data files; bit-identical reruns would additionally require pinning the full Python, Spot/BuDDy, PySAT/RC2, OCaml/PGSolver, and automata-translation stack.

\paragraph{Recreating MRS.}
The required problem data are a finite concurrent arena, one temporal objective $\gamma_i$ for every player $i\in N$, and a temporal specification $\varphi$. For the selected winner set $W\subseteq N$, witness acceptance is the exact payoff/specification
\[
 \theta_W=\varphi\wedge\bigwedge_{i\in W}\gamma_i
                    \wedge\bigwedge_{\ell\notin W}\neg\gamma_\ell.
\]
First, the SRML/RML model is parsed into an arena. Second, the formulas are syntactically classified as LTL--LTL, GR(1)--LTL, or GR(1)--GR(1); this class defines the Case column. LTL objectives use the automata-theoretic EVE route, optionally with tight and Spot-reduced B\"uchi automata; direct GR(1) cases use recurrence monitors and Streett/Rabin game machinery. Third, the tool builds the product $H_W$ for $\theta_W$.

Fourth, for every loser $\ell\notin W$, MRS separately solves the punishment game for \emph{that loser's own objective} $\gamma_\ell$, lifts the resulting punishment region into $H_W$, and retains a transition only if every unilateral alternative of every loser remains punishable. Intersecting these conditions yields the restricted acceptance graph $\widehat{H}_W$. Fifth, MRS searches this graph with the exact fragment procedure: a B\"uchi shortest-lasso graph search for LTL--LTL; direct breadth-first fair-lasso search for GR(1)--LTL; and MaxSAT (RC2) for GR(1)--GR(1). The implementation optimises within the winner set $W$ selected by EVE and decodes the result to the printed witness. It first minimises lasso length $|u|+|v|$ in edges; equal-length solutions are ordered by loop length and then prefix length. It does not minimise punishment-certificate size.

MRS optimises and emits the finite outcome lasso $uv^\omega$, which is a certificate of the selected equilibrium outcome and not by itself a full off-lasso strategy profile; Theorem~\ref{thm:correctness} shows how that lasso extends with punishment strategies to a finite-memory Nash-equilibrium profile. The optional machine-readable certificate adds on-lasso actions and available punishment data; punishment strategies are not emitted by every direct GR(1) run. Correctness of the outcome certificate rests on acceptance in $\widehat H_W$ and the punishing-secure restriction, not on the presence of that optional strategy payload.

\paragraph{Batch reproduction.}
The batch script records construction mode, search procedure, timeout status, graph sizes, winner-set metadata, and lasso statistics. To reproduce the paper tables, run exactly the 70 test experiments listed in the archived result file under EVE's standard extractor, the compact baseline, MRS, and the standard-product enumeration, always using the EVE-selected winner set $W$. All displayed tables and aggregate counts are derived from the archived result file; the main table repeats representative rows. Arena, product, restricted-graph, and lasso sizes are the primary structural checks under fixed procedures. Runtime differences are expected across machines, especially near the timeout boundary.

\paragraph{Table columns.}
Parentheses in the experiment name give the number of players.  \emph{Case} states the specification setting: LTL--LTL, GR(1)--LTL, or GR(1)--GR(1), with the first component describing the players' objectives and the second the specification. The archived result file maps each presentation label to its exact source model. Its winner-set and losing-player fields record the selected payoff vector, and the $|W|$ column reports the number of winners in that fixed set. Every \(x/y\) entry in a graph-size column means \(x\) states and \(y\) transitions. \emph{Arena} is the parsed concurrent game before temporal monitors or automata are added.  \emph{Product Graph} is the product before punishment restriction.  \emph{$\widehat{H}_W$} is the restricted acceptance graph after intersecting punishment regions and removing transitions that are not punishing-secure.  \emph{Std.} is the standard construction, measured by EVE and by the standard-product exact-enumeration ablation. \emph{Compact} reports the compact construction used by both the compact baseline and MRS.  \emph{Witness Graph} counts the states/transitions in the finite witness graph printed by each method. \emph{Lasso} is not an \(x/y\) column: it reports the scalar edge count $|u|+|v|$ of the selected ultimately periodic witness $uv^\omega$. Runtime is in seconds.  \textsc{to} denotes a 10 minute timeout, and a dash means that the method did not produce the corresponding graph or witness.

\paragraph{Compared methods and provenance.} EVE is the existing non-optimising witness extractor from the temporal equilibrium decision procedure. \emph{Baseline} is the compact CRS exhaustive exact enumerator on the same compact restricted graph used by MRS; it is the compact baseline referred to in the main text and reported in the Baseline columns of Table~\ref{tab:mrs-eval}. MRS uses the setting-specific procedures described in the main text and optimises within the EVE-selected winner set. The archived standard-product exact enumerator is used only for the Std. graph columns and for the standard-product counts below.

\paragraph{Graph-size aggregates.}
The main text reports witness length, agreement, and runtime; the graph-size effect of compact construction is recorded here. Across all 70 cases, compact product state and transition counts are smaller/equal/larger than the standard construction in 16/48/6 cases, with median reductions of 41.7\% in states and 43.3\% in transitions when smaller. For $\widehat{H}_W$, compact state counts are smaller/equal/larger in 20/41/9 cases, and transition counts in 21/40/9 cases, with median reductions of 37.6\% in states and 36.4\% in transitions when smaller. The standard-product enumeration separates construction effects from search effects: among its 56 completed pairs, MRS is shorter in 28 and equal in 28. Because compact and standard automata recognise the same temporal language while inducing different product-lasso spaces, a shorter compact lasso means that the compact product exposes a shorter accepting lasso, not that the Nash requirement was weakened.

\subsection{Benchmark Descriptions}

\begin{figure*}[t]
\centering
\setlength{\tabcolsep}{2pt}
\begin{tabular}{cc}
\includegraphics[width=.48\textwidth]{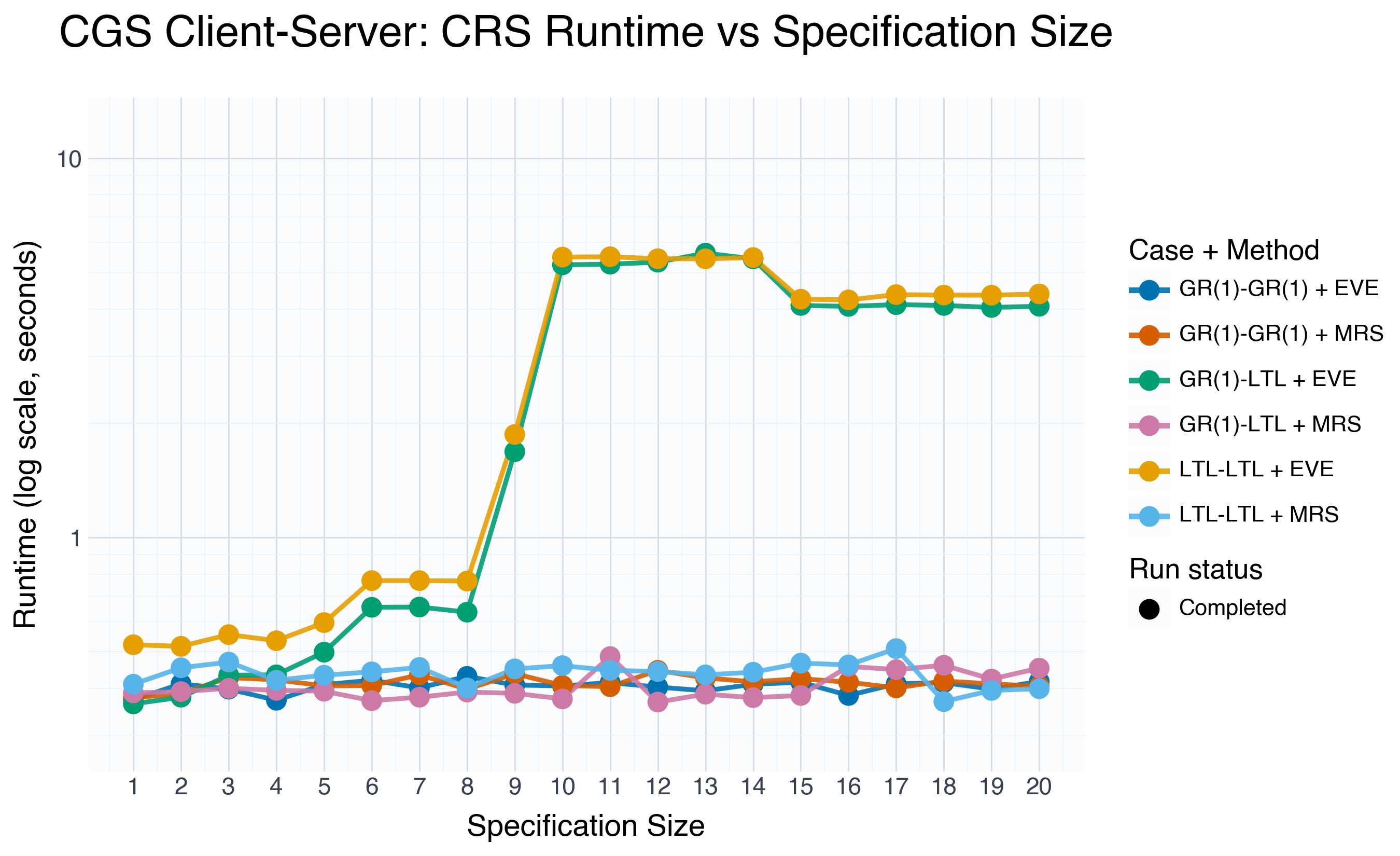} &
\includegraphics[width=.48\textwidth]{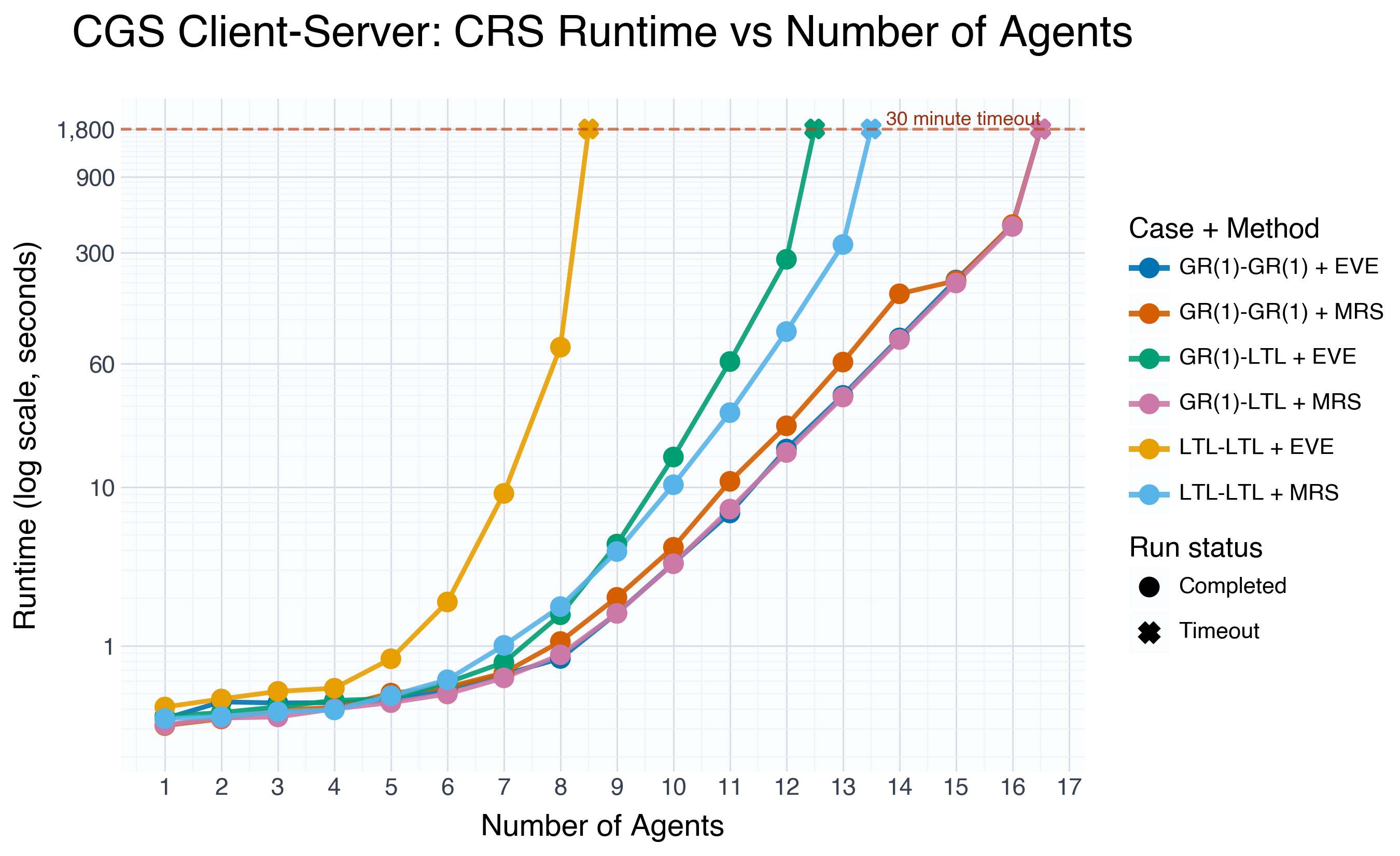} \\
\includegraphics[width=.48\textwidth]{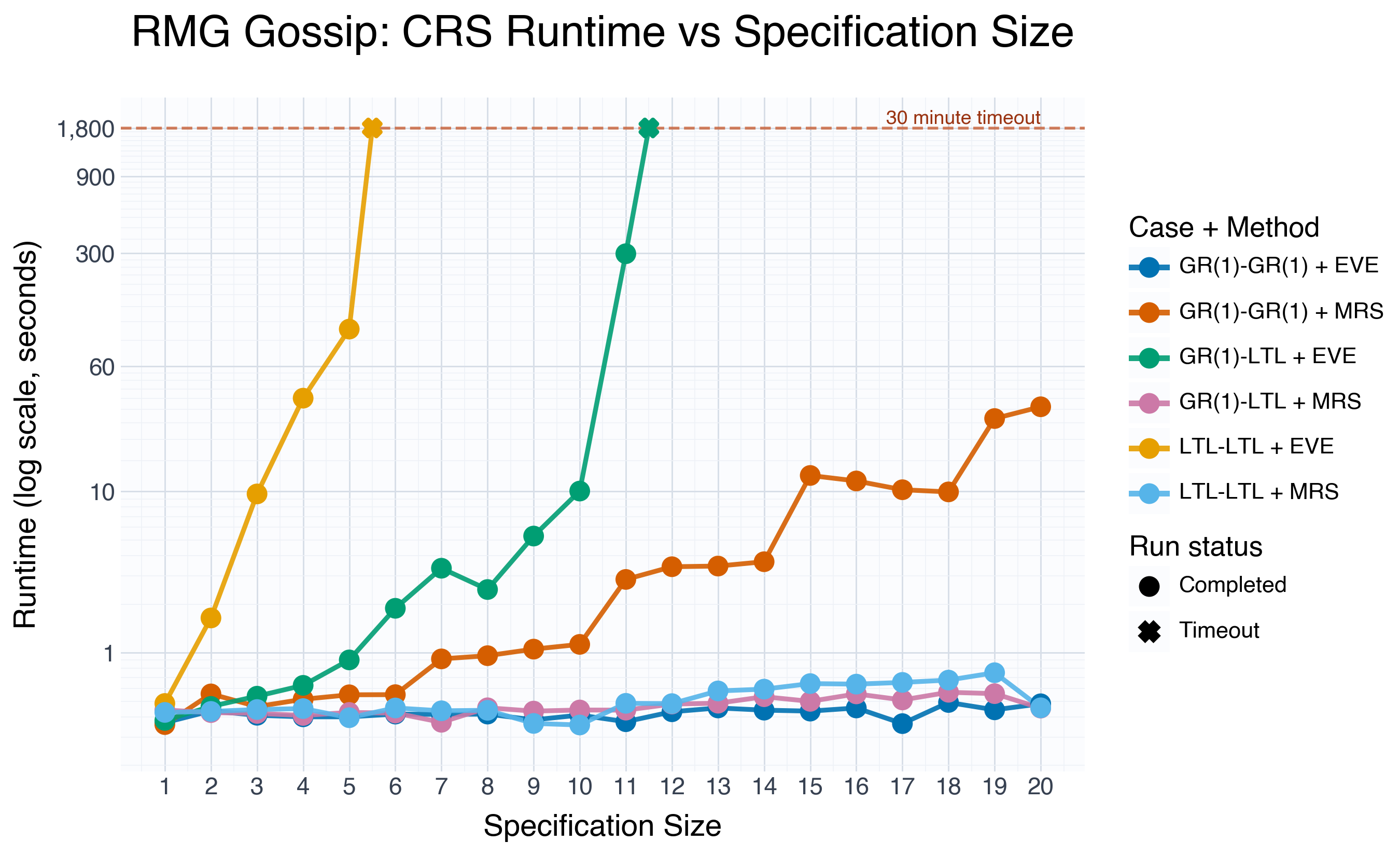} &
\includegraphics[width=.48\textwidth]{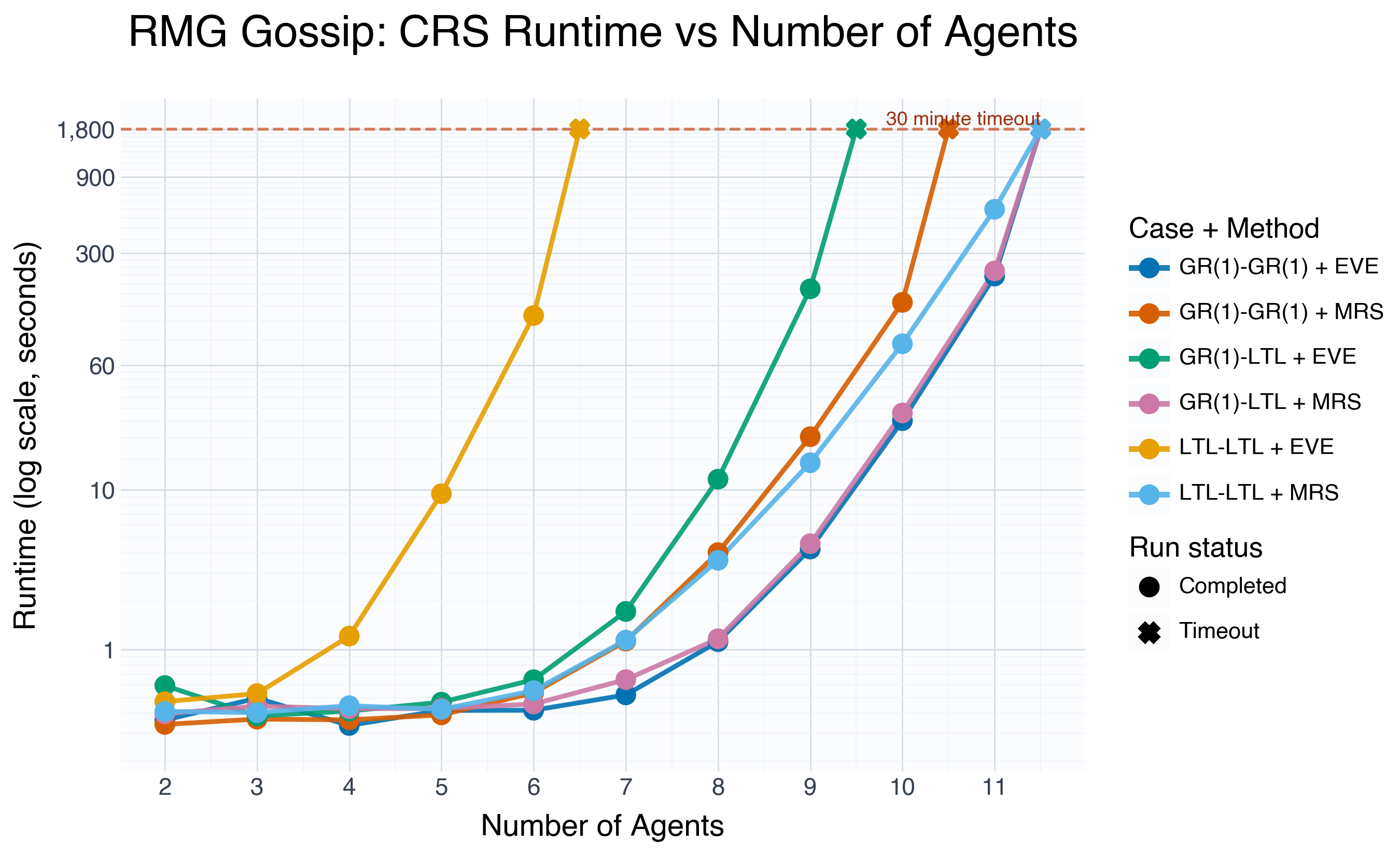}
\end{tabular}
\caption{Runtime scaling for CRS under EVE and MRS across LTL--LTL,
GR(1)--LTL, and GR(1)--GR(1).  The top row is client--server and the bottom row is gossip; the left column increases property terms at fixed arena and the right column increases players.  Points are measured wall-clock times on a logarithmic axis, and crosses mark the first 30 minute timeout for each method/family.}
\label{fig:evaluation-scaling}
\end{figure*}

\paragraph{Figure~\ref{fig:evaluation-scaling} scaling games and protocol.}
Four generated suites back the figure. The two player-scaling suites, \emph{client-server scaling} and \emph{gossip scaling}, grow the number of players: the dispatch generator adds one request player and its service/absorbing states at each step, and the gossip suite adds one server controlling a source/disseminated pair and extends the ``some pair disseminates'' property. The two property-term suites, \emph{client-server formula scaling} and \emph{gossip formula scaling}, instead keep the two-player dispatch or three-server gossip arena fixed while adding recurrence conjuncts to the specification. Thus ``property terms'' is a syntactic-size control, not a direct measurement of automaton complexity.

Each plot compares EVE's standard CRS run with MRS. For MRS, the winner set is fixed to the CRS-selected set when EVE completes; after EVE's first timeout, the continuation points use the generator's all-winner set. Fragment recognition then selects the exact MRS procedure. The archived scaling data cover the two generators and the two growth axes shown in Figure~\ref{fig:evaluation-scaling}. After the first timeout for a method/family, larger sizes for that method/family are omitted rather than executed; the figure plots only the first omitted point.

The three fragment families share a generator pattern but are not all logical translations. In particular, client-server LTL specifications eventual departure from idle, whereas its GR(1)--GR(1) specification requires recurrent departure; some formula-term sequences also change verdict as terms are added. The experiment therefore compares setting-specific scaling regimes, not an encoding-only causal effect. The gossip player suite is the cleaner semantic comparison: \texttt{GF} recurrence is written directly in LTL and as a GR(1) implication with antecedent \texttt{true}.

\paragraph{Detailed scaling results.}
\emph{Client-server players.}
Each added request expands the simultaneous action-profile relation. Across the completed direct run, the arena grows from \(3/6\) at one player to \(33/2{,}162{,}688\) states/transitions at 16 players, and the direct product grows from \(4/8\) to \(49/3{,}211{,}264\). LTL--LTL EVE completes through 8 players and times out at 9, while LTL--LTL MRS completes through 13 and times out at 14. GR(1)--LTL EVE completes through 12 and times out at 13, while GR(1)--LTL MRS completes through 16 and times out at 17. Direct GR(1)--GR(1) EVE and MRS both complete through 16 and time out at 17. At the 12-player mixed point, MRS takes \textbf{16.518 s}, compared with 271.894 s for EVE. At 16 players, GR(1)--GR(1) EVE and MRS take 446.776 s and \textbf{449.814 s}, respectively, showing that exact lasso optimisation rather than LTL translation is then the dominant cost.

\emph{Gossip players.}
With \(n\) servers, the recorded gossip arena has \(2^n\) states and \(3^n\) transitions. LTL--LTL EVE completes through 6 players and times out at 7; LTL--LTL MRS completes through 11 and times out at 12. GR(1)--LTL EVE completes through 9 and times out at 10; GR(1)--LTL MRS completes through 11 and times out at 12. Direct GR(1)--GR(1) EVE reaches 11 players (\(2048/177{,}147\), 216.483 s) and times out at 12, while direct MRS reaches 10 players (148.174 s) and times out at 11. The six-player all-LTL point illustrates the compact-construction effect: EVE takes 122.602 s, whereas MRS takes \textbf{0.553 s}. Removing LTL automata therefore helps, but the exponential concurrent arena and exact optimisation still determine the direct frontier.

\emph{Client-server property terms.}
The arena stays at \(5/20\), and all six method/family curves complete through 20 property terms. The largest EVE runtimes are 5.491 s for LTL--LTL and 5.612 s for GR(1)--LTL, while the corresponding MRS curves remain below 0.509 s and 0.485 s. The direct GR(1)--GR(1) curves stay essentially flat, with EVE between 0.372 and 0.430 s and MRS between 0.378 and 0.446 s. No property-term timeout arises on client--server: increasing the syntax in this fixed arena affects EVE's LTL-specification route, but not enough to dominate the 30 minute scaling cutoff.

\emph{Gossip property terms.}
This is the cleaner fixed-verdict sweep: every completed point is YES and the arena remains \(8/27\). LTL--LTL EVE completes through 5 terms, taking 101.711 s, and times out at 6; LTL--LTL MRS completes all 20 terms and stays below 0.751 s. GR(1)--LTL EVE completes through 11 terms, taking 298.603 s, and times out at 12; GR(1)--LTL MRS again completes all 20 terms and stays below 0.568 s. Direct GR(1)--GR(1) EVE completes all 20 terms between 0.363 and 0.491 s. Direct MRS also completes all 20 terms, but grows to \textbf{33.537 s} at 20 terms because MaxSAT is now optimising over the larger recurrence-requirement structure.

The curves show how the cost depends on the setting. General LTL automata drive the weakest CRS/EVE frontiers; compact MRS for a fixed winner set can postpone or remove those cutoffs, especially on all-LTL and mixed LTL-specification runs. Fully direct GR(1) retains recurrence requirements directly and avoids LTL specification automata, but its shortest-lasso problem remains \textsc{NP}-hard, so MaxSAT can become the visible bottleneck as players or recurrence terms grow. These curves are qualitative evidence, not proofs of worst-case classes: with one run per point over families that are not all semantics-preserving, they show how scaling depends on the setting, but they do not isolate the effect of the encoding and do not support statistical claims.

\subsection{Experiment-by-Experiment Game Catalogue}
\label{app:experiment-catalogue}

For traceability, the catalogue below uses the same Experiment names as the tables, with the Case column distinguishing rows that share a presentation name. Each entry summarises the corresponding model's modules, guarded transitions, player objectives, and specified property.

\paragraph{Dispatch inputs.}
\noindent\textbf{client-server (2), LTL--LTL.}
Two players independently request service.  Equal choices keep the dispatcher idle, whereas a unique request selects that player's service branch; repeating the same unique request commits the arena to a corresponding absorbing state. The cross-coupled LTL recurrence goals reward both direct and indirect service, and the specification asks whether the dispatcher eventually leaves idle.  This is the small direct-B\"uchi dispatch case.

\noindent\textbf{client-server (2), GR(1)--LTL.}
This input uses the same two-request dispatch arena, but writes each player's service requirement as a GR(1) recurrence implication with antecedent \texttt{true}.  Its stored system formula is \(\texttt{true}\rightarrow \neg\mathrm{G}s_0\), which the runtime classifies as an LTL specification; the row therefore checks GR(1) player goals with direct fair-set handling and an LTL system monitor.

\noindent\textbf{client-server (2), GR(1)--LTL.}
This mixed-fragment case reuses the dispatcher with conditional fairness promises \((\mathrm{G}\mathrm{F}a_i)\rightarrow (\mathrm{G}\mathrm{F}\,service_i)\) and an LTL specification that forbids permanent idleness.

\paragraph{Bisimulation-depth inputs.}
All eight games retain the same three-way conflict: Alice tries to reach \(p\), Bob tries to reach \(q\), and Charlie tries to avoid both forever. Only the number of intermediate branch states grows, so the family tests whether a short MRS witness survives increasingly large bisimulation-like product structure.

\noindent\textbf{bisim-ne1 (3).}
The base arena has states \(s_0,\ldots,s_5\) before its \(p\)-, \(q\)-, and avoidance outcomes; it is the shallowest instance of the conflict.

\noindent\textbf{bisim-ne2 (3).}
The arena extends the same branches to \(s_0,\ldots,s_8\), adding three intermediate states while leaving every player's objective unchanged.

\noindent\textbf{bisim-ne3 (3).}
The same reach--reach--avoid game is expanded to \(s_0,\ldots,s_{11}\); the experiment adds branch depth, not a new strategic condition.

\noindent\textbf{bisim-ne4 (3).}
The unchanged strategic conflict is embedded in an arena with \(s_0,\ldots,s_{14}\), increasing the temporal product explored before a terminal proposition is resolved.

\noindent\textbf{bisim-ne5 (3).}
This version uses \(s_0,\ldots,s_{17}\) and checks compact extraction through a still deeper copy of the same branching behaviour.

\noindent\textbf{bisim-ne6 (3).}
The arena grows to \(s_0,\ldots,s_{20}\), preserving Alice's eventual \(p\), Bob's eventual \(q\), Charlie's invariant avoidance, and the avoidance specification.

\noindent\textbf{bisim-ne7 (3).}
The arena has \(s_0,\ldots,s_{23}\).  This is the representative main-table case and tests whether MRS avoids carrying the full depth into its lasso.

\noindent\textbf{bisim-ne8 (3).}
The largest member has \(s_0,\ldots,s_{26}\); it maximises branch depth while holding the three objectives and specified avoidance property fixed.

\paragraph{Recurrence and capture inputs.}
\noindent\textbf{cop-2agent (2), LTL--LTL.}
Two reactive controllers form a cyclic handshake: one progresses \(a\!\rightarrow b\!\rightarrow e\) in response to the other's \(c,d,f\) states, the other progresses \(c\!\rightarrow d\!\rightarrow f\) in response to \(b,e\), and completion resets the cycle.  Their goals require recurrent \(e\) and \(d\), and the specification requires both recurrences.

\noindent\textbf{cop-3agent (3), LTL--LTL.}
This extends the two-controller handshake with a third latch \(g\), set when the two preceding controllers overlap in the required states and reset on joint completion.  The specification adds recurrent \(g\), testing a longer coordination dependency.

\noindent\textbf{cop-2agent-gr1-ltl (2), GR(1)--LTL.}
Two requests drive an explicit capture chain \(s_0\!\rightarrow s_1\!\rightarrow s_2\).  Conditional GR(1) goals require service for persistent requests, and the LTL specification is eventual arrival at \(s_2\).  The experiment is a small mixed-fragment reachability case.

\noindent\textbf{cop-3agent-gr1-ltl (3), GR(1)--LTL.}
A scout, containment player, and capture player successively move the arena through \(s_0\!\rightarrow s_1\!\rightarrow s_2\!\rightarrow s_3\). The specification asks eventually to reach \(s_3\), so this case lengthens the conditional-service chain by one strategic participant.

\noindent\textbf{gifford2 (2).}
Two players control votes \(v_1,v_2\) while the environment cycles through two service positions.  At the early position both votes---the strict majority---can force a return to \(s_0\); each player wants its own visit to be followed recurrently by that return.

\noindent\textbf{gifford3 (3).}
The cycle has three service positions and a two-vote strict-majority reset. It preserves the same per-player recurrent reset objectives while adding one voter and one position.

\noindent\textbf{gifford4 (4).}
Four players traverse four service positions; any strict majority of three can trigger the early reset.  The terminal position still returns to \(s_0\) unconditionally.

\noindent\textbf{gifford5 (5).}
Five positions are governed by five votes, and three agreeing votes form the strict majority.  The specified recurrence remains the designated player's visit followed by reset.

\noindent\textbf{gifford6 (6).}
The arena grows to six players and six service positions, with a four-vote strict majority. This is the first member for which the compact baseline reaches the timeout; EVE and MRS still return witnesses.

\noindent\textbf{gifford7 (7).}
Seven players and seven positions raise the action-profile dimension; four votes can reset an early position, and all local objectives retain the same visit-then-reset recurrence form.

\noindent\textbf{gifford8 (8).}
The largest cyclic instance has eight players and eight positions, requiring a five-vote strict majority for an early reset.  It maximises the family's coalitional punishment structure.

\paragraph{Gossip inputs.}
\noindent\textbf{gossip (3), LTL--LTL.}
Three servers can retain a source bit, disseminate it into a local gossip bit, or reset after a peer has disseminated.  Every server wants its own gossip bit to recur, and the specification asks for recurrent simultaneous dissemination by a pair.

\noindent\textbf{gossip (3), GR(1)--GR(1).}
The same three-server arena expresses local delivery as conditional GR(1) fairness, and its system implication asks recurrent source activity to yield recurrent pairwise dissemination.  It tests direct fairness sets on an unchanged gossip topology.

\noindent\textbf{gossip-3-gr1 (3).}
Three servers use several recurrence assumptions and guarantees rather than
one local goal each; server 1 additionally guarantees recurrence of server
2's gossip bit.  The specification requires recurrent pairwise gossip under recurrent
source activity, increasing formula structure at fixed player count.

\noindent\textbf{gossip-5-gr1 (5).}
Five servers form a longer chain of recurrence assumptions and guarantees. The system requires \(g_1\wedge g_2\wedge g_3\) to recur when \(s_1\) recurs, so both the coalition size and the fairness conjunction grow.

\noindent\textbf{gossip-protocol2 (2).}
Two one-bit servers initially hold information.  A server may release it and can be restored after the peer is released; each wants its own released state to recur, while the specification observes server 1.

\noindent\textbf{gossip-protocol3 (3).}
The same release-and-restore protocol has three servers, adding one independent choice bit and its corresponding recurrence goal.

\noindent\textbf{gossip-protocol4 (4).}
Four servers execute the same local protocol; restoration may be enabled by any released peer, increasing both arena branching and possible deviators.

\noindent\textbf{gossip-protocol5 (5).}
Five servers preserve the local release objective and the server-1 specification, isolating the cost of a larger synchronous product.

\noindent\textbf{gossip-protocol6 (6).}
Six server bits participate in the release-and-peer-restore dynamics, further expanding the action-profile arena without changing the temporal pattern.

\paragraph{Small and large service inputs.}
\noindent\textbf{small-clinic (2).}
Two players compete for a one-at-a-time clinic scheduler.  A unique request serves the matching clinic state and service returns to idle; the GR(1) specification requires both clinic states to recur.

\noindent\textbf{small-dispatch (2).}
Two queue requests share the same exclusive dispatcher.  Conditional GR(1) player goals require recurring service for recurring requests, while the LTL specification asks eventually to leave idle.

\noindent\textbf{small-warehouse (2).}
Two pickup-zone players share an exclusive scheduler.  LTL goals and the specification require recurring zone service followed immediately by idle, exercising the direct B\"uchi construction.

\noindent\textbf{large-logistics (5).}
Five couriers compete for five depot states \(d_1,\ldots,d_5\).  The arena grants only a unique request; GR(1) player goals are paired with an LTL next-idle service specification, isolating five-player mixed-fragment scaling.

\noindent\textbf{large-fleet (5).}
Five drones share five service zones \(z_1,\ldots,z_5\) under the direct one-request scheduler.  Every objective and the specification use LTL service-then-idle recurrence, providing the corresponding all-LTL case.

\noindent\textbf{large-grid (5).}
Five controllers share substations \(g_1,\ldots,g_5\).  Persistent requests receive conditional recurrent-service guarantees, while the system specification specifically requires recurrent service of \(g_1\) and \(g_3\); this is the five-player direct-GR(1) comparison.

\paragraph{Real-world-inspired service inputs.}
These compact games instantiate the service template; their domain labels name the allocated resource and do not imply an additional simulator.

\noindent\textbf{airport-gates (3).}
Three requests pass through \texttt{prep\_gate*} states before occupying gates A, B, or C.  Under recurrent idle time, the GR(1) specification requires all three gates to recur; the preparation layer increases path and witness length.

\noindent\textbf{assembly-line (4).}
Four station requests are staged through four preparation states and then return to idle.  The specification requires recurrent service at every station under recurrent idle, combining four-player fairness with the complex template.

\noindent\textbf{data-centre (4).}
Four rack requests are each routed through a rack-specific preparation state. Conditional GR(1) player goals are checked against an LTL specification requiring completed rack service followed by idle.

\noindent\textbf{drone-delivery (4).}
Four drone requests directly select four delivery zones, with no preparation phase.  The next-idle LTL specification records a completed delivery cycle, giving a simple four-player mixed-fragment allocator.

\noindent\textbf{elevator-bank (3).}
Three floor requests directly select floor-service states and then return to idle.  The GR(1) system requirement requires all three floors to recur whenever idle recurs.

\noindent\textbf{hospital-triage (3).}
Three triage requests pass through patient-specific preparation states before patients \(p_1,p_2,p_3\) are served.  The LTL specification recognises a completed service followed by idle, testing a staged three-player mixed game.

\noindent\textbf{pipeline-inspection (5).}
Five players directly schedule inspection of five pipeline segments. The direct GR(1) specification requires every segment to recur under recurrent idle, testing five fairness guarantees without preparation states.

\noindent\textbf{rail-crossing (2).}
Two track requests are staged through track-specific preparation states before service.  The player goals are conditional fairness requirements and the LTL specification asks for a track-service/idle completion.

\noindent\textbf{smart-grid (3).}
Three requests directly activate three supply states.  A GR(1) implication requires all supplies to recur when idle recurs, giving a simple direct-fairness allocation game.

\noindent\textbf{telecom-relay (4).}
Four relay requests pass through four preparation states before links are served.  The system requires every link to recur under recurrent idle, making this a four-player staged GR(1) case.

\noindent\textbf{traffic-lights (2).}
North--south and east--west requests directly select one green state when unique and return to idle after service.  The LTL specification asks for a green phase followed by idle; this is an exclusive two-direction scheduler, not the stateful intersection controller below.

\noindent\textbf{warehouse-robots (3).}
Three independent pickup requests directly select pickup states A, B, or C when unique.  The specification recognises pickup followed by idle, so this row is the simple scheduler variant rather than the joint-delivery game below.

\paragraph{Coordinated and stateful controller inputs.}
\noindent\textbf{data-centre (3).}
Three maintenance decisions are evaluated together: all three produce \texttt{healthy}, a nonempty proper subset produces \texttt{degraded}, and no maintenance produces \texttt{overload}.  Conditional health goals and the tick-to-health specification test simultaneous coalition formation.

\noindent\textbf{matching-pennies (2), LTL--LTL.}
Alice and Bob choose Boolean coins each round.  Alice wants equality to recur, Bob wants inequality to recur, and the base specification observes Bob's coin; this tiny adversarial arena isolates equilibrium and punishment correctness from graph size.

\noindent\textbf{matching-pennies (2), GR(1)--LTL.}
The same coin choices feed explicit \texttt{match}/\texttt{mismatch} states, but both conditional player goals now favour recurrent match and the LTL specification is \(\mathrm{G}\mathrm{F}\,match\).  It is therefore a related coordination game, not a semantics-preserving translation of the adversarial input.

\noindent\textbf{lego-forklift (1).}
One controller follows an ordered lift-at-A, move-to-B, drop, and reset cycle; the experiment checks whether MRS preserves that sequence.

\noindent\textbf{mcts-automotive-cell (2).}
Two robot requests issued alone produce \texttt{weld1} or \texttt{weld2}, whereas simultaneous requests cause an interrupt; either outcome returns to idle.  The specification requires both weld states to recur, testing conflict recovery and balanced service.

\noindent\textbf{multi-drone-patrol (4).}
Four drone signals yield \texttt{patrol\_ok} only when asserted together; every other combination yields \texttt{patrol\_bad}.  Conditional local goals and the tick-to-good-patrol specification require exact four-way synchronisation.

\noindent\textbf{supply-chain (3).}
Supply, production, and shipping advance the state through \texttt{stocked}, \texttt{produced}, and the absorbing \texttt{delivered} state.  The specification says recurrent demand must imply recurrent delivery, exercising ordered inter-player dependencies.

\noindent\textbf{traffic-intersection (2).}
The controller starts all red; a unique request grants north--south or east--west green, equal requests keep the initial state all red, and an active green persists without an opposing request or switches for a sole opposing request.  Fairness goals and the tick specification require recurrent useful green phases.

\noindent\textbf{warehouse-robots (3).}
Any pickup moves the warehouse from idle to loaded, but delivery is enabled only when all three pickup propositions hold together while loaded; delivery is then absorbing.  The LTL specification asks eventually to deliver, making this a three-way synchronisation and sequencing test.

\paragraph{Cross-fragment stress inputs.}
The final twelve experiments use controlled template changes to distinguish player-count growth from formula-fragment effects.

\noindent\textbf{n3 (3), LTL--LTL.}
Three players use direct service states, LTL service-then-idle player goals, and an LTL specification that some completed service recurs.

\noindent\textbf{n5 (5), LTL--LTL.}
The same all-LTL direct allocator has five players and targets, enlarging the action-profile arena while preserving the formulas' shape.

\noindent\textbf{n8 (8), LTL--LTL.}
Eight players give the largest direct all-LTL allocator, isolating the effect of player growth on B\"uchi products and witness extraction.

\noindent\textbf{n3 (3), GR(1)--LTL.}
Three direct-service players use conditional GR(1) goals, while the system uses the LTL service-then-idle specification.

\noindent\textbf{n5 (5), GR(1)--LTL.}
The mixed-fragment direct allocator grows to five players without changing its local fairness or system-specification pattern.

\noindent\textbf{n8 (8), GR(1)--LTL.}
Eight direct-service players form the largest GR(1)--LTL player-scaling case and stress the action-profile arena while retaining direct fairness handling.

\noindent\textbf{n3 (3), GR(1)--GR(1).}
Three players use conditional GR(1) service goals and a GR(1) specification requiring all three targets to recur under recurrent idle.

\noindent\textbf{n5 (5), GR(1)--GR(1).}
Five direct-service players retain the direct recurrence implication and expand the number of fairness sets and action profiles.

\noindent\textbf{n8 (8), GR(1)--GR(1).}
Eight players give the largest direct-GR(1) direct allocator, testing MRS's fairness-set representation without LTL monitor growth.

\noindent\textbf{complex-n4 (4), LTL--LTL.}
Four services each acquire a preparation state before completion; all player goals and the specification are LTL service-then-idle recurrences.  Relative to the direct cases, it increases path depth at fixed player count.

\noindent\textbf{complex-n4 (4), GR(1)--LTL.}
The same four staged services use conditional GR(1) player goals and the LTL completion specification, isolating mixed-fragment formula handling from the added preparation states.

\noindent\textbf{complex-n4 (4), GR(1)--GR(1).}
Four staged services use GR(1) player goals and a GR(1) specification requiring every service to recur under recurrent idle.  This is the direct-fairness counterpart to the two complex four-player inputs.

\subsection{Full Benchmark Results}

The following tables report the CRS benchmark results for a fixed winner set used in the evaluation, grouped by benchmark type rather than by specification class. Table~\ref{tab:full-normal} contains the classical and synthetic benchmarks (40 test experiments), Table~\ref{tab:full-application} contains the real-world-inspired application models (18 test experiments), and Table~\ref{tab:full-extreme} contains the cross-fragment stress tests (12 test experiments). Together they list each of the 70 benchmark test experiments exactly once; the main-text table repeats twelve representative rows.

Read each row as a staged reproducibility record. Arena size is measured after parsing, Product Graph after building the full acceptance product \(H_W\), $\widehat{H}_W$ after punishment filtering and secure-edge filtering, and Witness Graph after decoding the selected run. In the Arena, Product Graph, $\widehat{H}_W$, and Witness Graph blocks, \(x/y\) means \(x\) states and \(y\) transitions; the Lasso block instead reports the single edge count \( |u|+|v| \). The $|W|$ column reports the size of the fixed EVE-selected winner set used by every method in that row. Rows sharing a presentation name may be different inputs or formula classes; the archived per-run file and paper-table projection remain authoritative for the input mapping, exact winner set, ten per-run timings, and every reported value.

All timeouts use the main table's 10 minute cap. Baseline timeouts concern compact exact enumeration; standard-product enumeration timeouts are retained in the archived ablation data. EVE and MRS complete all 70 recorded test experiments. A dash means that a run did not produce that graph or witness field.

For a direct audit, run the four archived roles on the listed input mapping: EVE winner-set discovery and witness extraction, compact exact enumeration, MRS, and standard-product exact enumeration as an ablation. The controlled main comparison is compact-versus-compact with the same $W$; the standard-product data separate construction effects from search-procedure effects.

Across the full tables, the same patterns as the main table repeat. Compact construction matters most in LTL--LTL families, where the standard searched graph often grows with the automaton route but the compact graph stays close to the arena. Exact compact enumeration is useful as a correctness check, but it becomes the least robust method on larger rows because it searches the compact graph by brute force. MRS keeps the compact graph and replaces enumeration with the setting-specific lasso search, so it preserves the compact baseline optimum when both terminate while completing every recorded case. Direct GR(1)--GR(1) rows are the main runtime caveat: they usually give shorter witnesses, but the shortest-lasso optimisation problem itself is harder, so MRS can be slower even when the witness is much smaller.

\begin{table*}[t]
\centering
\scriptsize
\setlength{\tabcolsep}{1.1pt}
\resizebox{\textwidth}{!}{%
\begin{tabular}{p{.17\textwidth}|c|c|c|ccc|cc|cc|ccc|ccc}
\multirow{2}{*}{Experiment} & \multirow{2}{*}{Case} & \multirow{2}{*}{Arena} & \multirow{2}{*}{$|W|$} & \multicolumn{3}{c|}{Runtime (seconds)} & \multicolumn{2}{c|}{Product Graph} & \multicolumn{2}{c|}{$\widehat{H}_W$} & \multicolumn{3}{c|}{Witness Graph} & \multicolumn{3}{c}{Lasso} \\
\cline{5-7} \cline{8-9} \cline{10-11} \cline{12-14} \cline{15-17}
 & & & & EVE & Baseline & MRS & Std. & Compact & Std. & Compact & EVE & Baseline & MRS & EVE & Baseline & MRS \\
\hline
data-centre (3) & GR(1)--GR(1) & 3/24 & 3 & 0.403 & 0.411 & 0.427 & 44/234 & 44/234 & 44/234 & 44/234 & 2/3 & 1/1 & \textbf{1/1} & 3 & 2 & \textbf{2} \\
gossip (3) & GR(1)--GR(1) & 8/27 & 3 & 0.35 & 0.357 & 0.383 & 105/397 & 105/397 & 105/397 & 105/397 & 4/4 & 3/4 & \textbf{3/3} & 4 & 4 & 4 \\
gossip-3-gr1 (3) & GR(1)--GR(1) & 8/27 & 3 & 0.359 & 0.388 & 0.57 & 525/1669 & 525/1669 & 525/1669 & 525/1669 & 10/11 & 4/6 & \textbf{5/6} & 11 & 6 & \textbf{6} \\
gossip-5-gr1 (5) & GR(1)--GR(1) & 32/243 & 5 & 3.783 & 10.648 & 270.493 & 66772/481503 & 66772/481503 & 66772/481503 & 66772/481503 & 40/41 & 5/6 & \textbf{5/6} & 41 & 6 & \textbf{6} \\
multi-drone-patrol (4) & GR(1)--GR(1) & 2/32 & 4 & 0.4 & 0.409 & 0.431 & 90/536 & 90/536 & 90/536 & 90/536 & 2/3 & 2/2 & \textbf{2/2} & 3 & 2 & \textbf{2} \\
supply-chain (3) & GR(1)--GR(1) & 4/32 & 3 & 0.399 & 0.406 & 0.451 & 82/328 & 82/328 & 82/328 & 82/328 & 5/5 & 4/4 & \textbf{4/4} & 5 & 5 & 5 \\
traffic-intersection (2) & GR(1)--GR(1) & 3/12 & 2 & 0.392 & 0.398 & 0.404 & 68/206 & 68/206 & 68/206 & 68/206 & 5/5 & 2/2 & \textbf{2/2} & 5 & 3 & \textbf{3} \\
client-server (2) & GR(1)--LTL & 5/20 & 2 & 0.411 & 0.438 & 0.448 & 10/40 & \textbf{8/32} & 10/40 & \textbf{8/32} & 4/4 & 3/3 & \textbf{3/3} & 4 & 3 & \textbf{3} \\
client-server (2) & GR(1)--LTL & 5/20 & 2 & 0.423 & 0.436 & 0.438 & 30/120 & \textbf{26/104} & 30/120 & \textbf{26/104} & 4/4 & 3/3 & \textbf{2/3} & 4 & 3 & \textbf{3} \\
cop-2agent-gr1-ltl (2) & GR(1)--LTL & 3/12 & 2 & 0.413 & 0.429 & \textbf{0.403} & 18/72 & \textbf{15/60} & 18/72 & \textbf{15/60} & 6/6 & 3/3 & \textbf{3/3} & 6 & 4 & \textbf{4} \\
cop-3agent-gr1-ltl (3) & GR(1)--LTL & 4/32 & 3 & 0.465 & 0.456 & \textbf{0.439} & 49/392 & \textbf{41/328} & 49/392 & \textbf{41/328} & 6/7 & 4/4 & \textbf{4/4} & 7 & 5 & \textbf{5} \\
lego-forklift (1) & GR(1)--LTL & 4/24 & 1 & 0.385 & 0.439 & 0.436 & 12/72 & \textbf{11/66} & 12/72 & \textbf{11/66} & 5/5 & 4/4 & \textbf{4/4} & 5 & 4 & \textbf{4} \\
matching-pennies (2) & GR(1)--LTL & 2/8 & 2 & 0.41 & 0.42 & 0.418 & 18/72 & \textbf{11/44} & 18/72 & \textbf{11/44} & 2/3 & 1/1 & \textbf{1/1} & 3 & 2 & \textbf{2} \\
mcts-automotive-cell (2) & GR(1)--LTL & 4/16 & 2 & 0.402 & 0.426 & 0.413 & 29/116 & \textbf{22/88} & 29/116 & \textbf{22/88} & 6/7 & 3/4 & \textbf{3/4} & 7 & 4 & \textbf{4} \\
warehouse-robots (3) & GR(1)--LTL & 3/24 & 3 & 0.424 & 0.428 & \textbf{0.424} & 33/264 & \textbf{25/200} & 33/264 & \textbf{25/200} & 5/6 & 3/3 & \textbf{3/3} & 6 & 4 & \textbf{4} \\
bisim-ne1 (3) & LTL--LTL & 6/96 & 1 & 0.509 & 0.503 & \textbf{0.442} & 8/128 & \textbf{6/96} & 4/48 & 4/48 & 2/2 & 2/2 & 2/2 & 2 & 2 & 2 \\
bisim-ne2 (3) & LTL--LTL & 9/144 & 1 & 0.534 & 0.522 & \textbf{0.482} & 15/240 & \textbf{13/208} & 5/64 & 5/64 & 3/3 & 3/3 & 3/3 & 3 & 3 & 3 \\
bisim-ne3 (3) & LTL--LTL & 12/192 & 1 & 0.57 & 0.562 & \textbf{0.502} & 23/368 & \textbf{21/336} & 6/80 & 6/80 & 4/4 & 4/4 & 4/4 & 4 & 4 & 4 \\
bisim-ne4 (3) & LTL--LTL & 15/240 & 1 & 0.578 & 0.722 & \textbf{0.524} & 33/528 & \textbf{29/464} & 7/96 & 7/96 & 5/5 & 5/5 & 5/5 & 5 & 5 & 5 \\
bisim-ne5 (3) & LTL--LTL & 18/288 & 1 & 0.618 & 2.922 & \textbf{0.554} & 43/688 & \textbf{37/592} & 8/112 & 8/112 & 6/6 & 6/6 & 6/6 & 6 & 6 & 6 \\
bisim-ne6 (3) & LTL--LTL & 21/336 & 1 & 0.684 & 37.864 & \textbf{0.594} & 53/848 & \textbf{45/720} & 9/128 & 9/128 & 7/7 & 7/7 & 7/7 & 7 & 7 & 7 \\
bisim-ne7 (3) & LTL--LTL & 24/384 & 1 & 0.72 & 598.031 & \textbf{0.641} & 63/1008 & \textbf{53/848} & 10/144 & 10/144 & 8/8 & 8/8 & 8/8 & 8 & 8 & 8 \\
bisim-ne8 (3) & LTL--LTL & 27/432 & 1 & 0.762 & \textsc{to} & \textbf{0.692} & 73/1168 & \textbf{61/976} & 11/160 & \textbf{11/144} & 9/9 & $-$ & 9/9 & 9 & $-$ & 9 \\
client-server (2) & LTL--LTL & 5/20 & 2 & 0.473 & 0.456 & \textbf{0.429} & 13/52 & \textbf{5/20} & 10/30 & \textbf{4/10} & 4/4 & 3/3 & \textbf{3/3} & 4 & 3 & \textbf{3} \\
cop-2agent (2) & LTL--LTL & 6/7 & 2 & 0.462 & 0.465 & \textbf{0.419} & 11/11 & \textbf{7/8} & 11/11 & \textbf{6/6} & 11/11 & 6/6 & \textbf{6/6} & 11 & 6 & \textbf{6} \\
cop-3agent (3) & LTL--LTL & 6/7 & 3 & 0.478 & 0.462 & \textbf{0.432} & 9/9 & 9/9 & 9/9 & 9/9 & 9/9 & 9/9 & 9/9 & 9 & 9 & 9 \\
gifford2 (2) & LTL--LTL & 3/8 & 2 & 0.49 & 0.492 & \textbf{0.454} & 5/16 & 5/16 & 5/16 & 5/16 & 5/6 & 5/6 & 6/6 & 6 & 6 & 6 \\
gifford3 (3) & LTL--LTL & 4/20 & 3 & 0.51 & 0.51 & \textbf{0.438} & 7/44 & 7/44 & 7/44 & 7/44 & 7/10 & 7/10 & 10/10 & 10 & 10 & 10 \\
gifford4 (4) & LTL--LTL & 5/48 & 4 & 0.516 & 1.792 & \textbf{0.452} & 9/112 & 9/112 & 9/112 & 9/112 & 9/15 & 9/15 & 15/15 & 15 & 15 & 15 \\
gifford5 (5) & LTL--LTL & 6/112 & 5 & 0.6 & 176.004 & \textbf{0.434} & 11/272 & 11/272 & 11/272 & 11/272 & 11/21 & 11/21 & 21/21 & 21 & 21 & 21 \\
gifford6 (6) & LTL--LTL & 7/256 & 6 & 0.82 & \textsc{to} & \textbf{0.63} & 13/640 & 79/4096 & 13/640 & 79/4096 & 13/28 & $-$ & 28/28 & 28 & $-$ & 28 \\
gifford7 (7) & LTL--LTL & 8/576 & 7 & 1.822 & \textsc{to} & \textbf{1.046} & 15/1472 & 106/10880 & 15/1472 & 106/10880 & 15/36 & $-$ & 36/36 & 36 & $-$ & 36 \\
gifford8 (8) & LTL--LTL & 9/1280 & 8 & 7.586 & \textsc{to} & \textbf{2.386} & 17/3328 & 137/27904 & 17/3328 & 137/27904 & 17/45 & $-$ & 45/45 & 45 & $-$ & 45 \\
gossip (3) & LTL--LTL & 8/27 & 3 & 0.461 & 0.419 & \textbf{0.373} & 37/147 & \textbf{9/28} & 37/146 & \textbf{9/24} & 4/4 & 3/3 & \textbf{3/3} & 4 & 3 & \textbf{3} \\
gossip-protocol2 (2) & LTL--LTL & 4/9 & 2 & 0.488 & 0.482 & \textbf{0.459} & 12/28 & \textbf{5/10} & 12/27 & \textbf{5/7} & 4/4 & 3/3 & \textbf{3/3} & 4 & 3 & \textbf{3} \\
gossip-protocol3 (3) & LTL--LTL & 8/27 & 3 & 0.514 & 0.489 & \textbf{0.434} & 37/147 & \textbf{9/28} & 37/146 & \textbf{9/24} & 4/4 & 3/3 & \textbf{3/3} & 4 & 3 & \textbf{3} \\
gossip-protocol4 (4) & LTL--LTL & 16/81 & 4 & 0.878 & 0.49 & \textbf{0.442} & 110/726 & \textbf{17/82} & 110/725 & \textbf{17/77} & 4/4 & 3/3 & \textbf{3/3} & 4 & 3 & \textbf{3} \\
gossip-protocol5 (5) & LTL--LTL & 32/243 & 5 & 4.156 & 0.552 & \textbf{0.488} & 319/3521 & \textbf{33/244} & 319/3520 & \textbf{33/238} & 4/4 & 3/3 & \textbf{3/3} & 4 & 3 & \textbf{3} \\
gossip-protocol6 (6) & LTL--LTL & 64/729 & 6 & 53.622 & 0.696 & \textbf{0.6} & 916/17072 & \textbf{65/730} & 916/17071 & \textbf{65/723} & 4/4 & 3/3 & \textbf{3/3} & 4 & 3 & \textbf{3} \\
matching-pennies (2) & LTL--LTL & 4/16 & 2 & 0.579 & 0.456 & \textbf{0.416} & 13/52 & \textbf{5/20} & 13/50 & \textbf{5/14} & 4/4 & 3/3 & \textbf{3/3} & 4 & 3 & \textbf{3} \\
\end{tabular}%
}
\caption{Classical and synthetic CRS benchmark results for a fixed winner set. Parentheses give the number of players, and $|W|$ gives the number of winners in the EVE-selected winner set. Each runtime is the median of ten runs. Every \(x/y\) graph entry is states/transitions; lasso entries are the scalar edge count $|u|+|v|$. Bold marks highlighted MRS gains or compact graph reductions.}
\label{tab:full-normal}
\end{table*}

\begin{table*}[t]
\centering
\scriptsize
\setlength{\tabcolsep}{1.1pt}
\resizebox{\textwidth}{!}{%
\begin{tabular}{p{.17\textwidth}|c|c|c|ccc|cc|cc|ccc|ccc}
\multirow{2}{*}{Experiment} & \multirow{2}{*}{Case} & \multirow{2}{*}{Arena} & \multirow{2}{*}{$|W|$} & \multicolumn{3}{c|}{Runtime (seconds)} & \multicolumn{2}{c|}{Product Graph} & \multicolumn{2}{c|}{$\widehat{H}_W$} & \multicolumn{3}{c|}{Witness Graph} & \multicolumn{3}{c}{Lasso} \\
\cline{5-7} \cline{8-9} \cline{10-11} \cline{12-14} \cline{15-17}
 & & & & EVE & Baseline & MRS & Std. & Compact & Std. & Compact & EVE & Baseline & MRS & EVE & Baseline & MRS \\
\hline
airport-gates (3) & GR(1)--GR(1) & 7/56 & 3 & 0.397 & 5.932 & 0.676 & 122/585 & 122/585 & 122/585 & 122/585 & 14/26 & 7/10 & \textbf{7/10} & 26 & 10 & \textbf{10} \\
assembly-line (4) & GR(1)--GR(1) & 9/144 & 4 & 0.422 & \textsc{to} & 3.108 & 368/2565 & 368/2565 & 368/2565 & 368/2565 & 19/35 & $-$ & \textbf{9/13} & 35 & $-$ & \textbf{13} \\
elevator-bank (3) & GR(1)--GR(1) & 4/32 & 3 & 0.409 & 0.481 & 0.478 & 62/372 & 62/372 & 62/372 & 62/372 & 13/17 & 4/7 & \textbf{4/7} & 17 & 7 & \textbf{7} \\
pipeline-inspection (5) & GR(1)--GR(1) & 6/192 & 5 & 0.434 & \textsc{to} & 2.253 & 362/4988 & 362/4988 & 362/4988 & 362/4988 & 21/29 & $-$ & \textbf{6/11} & 29 & $-$ & \textbf{11} \\
smart-grid (3) & GR(1)--GR(1) & 4/32 & 3 & 0.396 & 0.47 & 0.462 & 62/372 & 62/372 & 62/372 & 62/372 & 13/17 & 4/7 & \textbf{4/7} & 17 & 7 & \textbf{7} \\
telecom-relay (4) & GR(1)--GR(1) & 9/144 & 4 & 0.418 & \textsc{to} & 3.03 & 368/2565 & 368/2565 & 368/2565 & 368/2565 & 19/35 & $-$ & \textbf{9/13} & 35 & $-$ & \textbf{13} \\
data-centre (4) & GR(1)--LTL & 9/144 & 4 & 0.522 & 0.489 & \textbf{0.464} & 104/1664 & 104/1664 & 104/1664 & 104/1664 & 10/14 & 3/3 & \textbf{3/3} & 14 & 3 & \textbf{3} \\
drone-delivery (4) & GR(1)--LTL & 5/80 & 4 & 0.436 & 0.468 & 0.44 & 40/640 & 40/640 & 40/640 & 40/640 & 6/9 & 2/2 & \textbf{2/2} & 9 & 2 & \textbf{2} \\
hospital-triage (3) & GR(1)--LTL & 7/56 & 3 & 0.446 & 0.459 & \textbf{0.43} & 46/368 & 46/368 & 46/368 & 46/368 & 8/11 & 3/3 & \textbf{3/3} & 11 & 3 & \textbf{3} \\
large-grid (5) & GR(1)--LTL & 6/192 & 5 & 0.603 & 0.78 & \textbf{0.446} & 124/3968 & \textbf{82/2624} & 124/3968 & \textbf{82/2624} & 9/17 & 3/4 & \textbf{3/4} & 17 & 4 & \textbf{4} \\
large-logistics (5) & GR(1)--LTL & 6/192 & 5 & 0.55 & 0.565 & \textbf{0.444} & 74/2368 & 74/2368 & 74/2368 & 74/2368 & 7/11 & 2/2 & \textbf{2/2} & 11 & 2 & \textbf{2} \\
rail-crossing (2) & GR(1)--LTL & 5/20 & 2 & 0.4 & 0.426 & 0.439 & 20/80 & 20/80 & 20/80 & 20/80 & 6/8 & 3/3 & \textbf{3/3} & 8 & 3 & \textbf{3} \\
small-clinic (2) & GR(1)--LTL & 3/12 & 2 & 0.416 & 0.428 & 0.417 & 22/88 & \textbf{14/56} & 22/88 & \textbf{14/56} & 6/7 & 3/4 & \textbf{3/4} & 7 & 4 & \textbf{4} \\
small-dispatch (2) & GR(1)--LTL & 3/12 & 2 & 0.394 & 0.428 & 0.422 & 14/56 & \textbf{10/40} & 14/56 & \textbf{10/40} & 5/7 & 2/2 & \textbf{2/3} & 7 & 3 & \textbf{3} \\
traffic-lights (2) & GR(1)--LTL & 3/12 & 2 & 0.396 & 0.432 & 0.418 & 12/48 & 12/48 & 12/48 & 12/48 & 4/5 & 2/2 & \textbf{2/2} & 5 & 2 & \textbf{2} \\
warehouse-robots (3) & GR(1)--LTL & 4/32 & 3 & 0.408 & 0.431 & 0.428 & 22/176 & 22/176 & 22/176 & 22/176 & 5/7 & 2/2 & \textbf{2/2} & 7 & 2 & \textbf{2} \\
large-fleet (5) & LTL--LTL & 6/192 & 5 & 0.667 & \textsc{to} & \textbf{0.518} & 11/352 & 61/1983 & 11/325 & 61/1983 & 11/11 & $-$ & 11/11 & 11 & $-$ & 11 \\
small-warehouse (2) & LTL--LTL & 3/12 & 2 & 0.47 & 0.464 & \textbf{0.43} & 5/20 & 6/24 & 5/18 & 6/22 & 5/5 & 5/5 & 5/5 & 5 & 5 & 5 \\
\end{tabular}%
}
\caption{Real-world-inspired CRS benchmark results for a fixed winner set. Parentheses give the number of players, and $|W|$ gives the number of winners in the EVE-selected winner set. Each runtime is the median of ten runs. Every \(x/y\) graph entry is states/transitions; lasso entries are the scalar edge count $|u|+|v|$. Bold marks highlighted MRS gains or compact graph reductions.}
\label{tab:full-application}
\end{table*}

\begin{table*}[t]
\centering
\scriptsize
\setlength{\tabcolsep}{1.1pt}
\resizebox{\textwidth}{!}{%
\begin{tabular}{p{.17\textwidth}|c|c|c|ccc|cc|cc|ccc|ccc}
\multirow{2}{*}{Experiment} & \multirow{2}{*}{Case} & \multirow{2}{*}{Arena} & \multirow{2}{*}{$|W|$} & \multicolumn{3}{c|}{Runtime (seconds)} & \multicolumn{2}{c|}{Product Graph} & \multicolumn{2}{c|}{$\widehat{H}_W$} & \multicolumn{3}{c|}{Witness Graph} & \multicolumn{3}{c}{Lasso} \\
\cline{5-7} \cline{8-9} \cline{10-11} \cline{12-14} \cline{15-17}
 & & & & EVE & Baseline & MRS & Std. & Compact & Std. & Compact & EVE & Baseline & MRS & EVE & Baseline & MRS \\
\hline
complex-n4 (4) & GR(1)--GR(1) & 9/144 & 4 & 0.444 & \textsc{to} & 3.081 & 368/2565 & 368/2565 & 368/2565 & 368/2565 & 19/35 & $-$ & \textbf{9/13} & 35 & $-$ & \textbf{13} \\
n3 (3) & GR(1)--GR(1) & 4/32 & 3 & 0.396 & 0.455 & 0.459 & 62/372 & 62/372 & 62/372 & 62/372 & 13/17 & 4/7 & \textbf{4/7} & 17 & 7 & \textbf{7} \\
n5 (5) & GR(1)--GR(1) & 6/192 & 5 & 0.432 & \textsc{to} & 2.262 & 362/4988 & 362/4988 & 362/4988 & 362/4988 & 21/29 & $-$ & \textbf{6/11} & 29 & $-$ & \textbf{11} \\
n8 (8) & GR(1)--GR(1) & 9/2304 & 8 & 2.134 & \textsc{to} & 284.202 & 4210/159504 & 4210/159504 & 4210/159504 & 4210/159504 & 33/47 & $-$ & \textbf{9/17} & 47 & $-$ & \textbf{17} \\
complex-n4 (4) & GR(1)--LTL & 9/144 & 4 & 0.494 & 0.521 & \textbf{0.445} & 104/1664 & 104/1664 & 104/1664 & 104/1664 & 10/14 & 3/3 & \textbf{3/3} & 14 & 3 & \textbf{3} \\
n3 (3) & GR(1)--LTL & 4/32 & 3 & 0.392 & 0.442 & 0.423 & 22/176 & 22/176 & 22/176 & 22/176 & 5/7 & 2/2 & \textbf{2/2} & 7 & 2 & \textbf{2} \\
n5 (5) & GR(1)--LTL & 6/192 & 5 & 0.561 & 0.595 & \textbf{0.458} & 74/2368 & 74/2368 & 74/2368 & 74/2368 & 7/11 & 2/2 & \textbf{2/2} & 11 & 2 & \textbf{2} \\
n8 (8) & GR(1)--LTL & 9/2304 & 8 & 133.934 & 132.956 & \textbf{2.092} & 528/135168 & 528/135168 & 528/135168 & 528/135168 & 10/17 & 2/2 & \textbf{2/2} & 17 & 2 & \textbf{2} \\
complex-n4 (4) & LTL--LTL & 9/144 & 4 & 0.72 & \textsc{to} & \textbf{0.468} & 13/208 & 57/976 & 13/196 & 57/976 & 13/13 & $-$ & 13/13 & 13 & $-$ & 13 \\
n3 (3) & LTL--LTL & 4/32 & 3 & 0.496 & 0.544 & \textbf{0.426} & 7/56 & 8/64 & 7/51 & 8/59 & 7/7 & 7/7 & 7/7 & 7 & 7 & 7 \\
n5 (5) & LTL--LTL & 6/192 & 5 & 0.674 & \textsc{to} & \textbf{0.503} & 11/352 & 61/1983 & 11/325 & 61/1983 & 11/11 & $-$ & 11/11 & 11 & $-$ & 11 \\
n8 (8) & LTL--LTL & 9/2304 & 8 & 18.686 & \textsc{to} & \textbf{2.015} & 17/4352 & 145/37193 & 17/4104 & 145/37193 & 17/17 & $-$ & 17/17 & 17 & $-$ & 17 \\
\end{tabular}%
}
\caption{Fixed-winner-set CRS stress-test results. Parentheses give the number of players, and $|W|$ gives the number of winners in the EVE-selected winner set. Each runtime is the median of ten runs. Every \(x/y\) graph entry is states/transitions; lasso entries are the scalar edge count $|u|+|v|$. Bold marks highlighted MRS gains or compact graph reductions.}
\label{tab:full-extreme}
\end{table*}

\end{document}